\documentclass{ncomms}

\sideinfo{%
  \infoitem{\textbf{Preprint}}%
  \infoitem{\textbf{\today}}}

\title{\textbf{Structured light writes real-space Chern textures in topological insulator films}}

\author[1,*]{Mohammad Shafiei}
\author[1,+]{Milorad V. Milo\v{s}evi\'c}
\affil[1]{COMMIT, Department of Physics \& NANOlight Center of Excellence, University of Antwerp, Groenenborgerlaan 171, B-2020 Antwerp, Belgium.}

\affil[*]{ {\color{NCblue}mohammad.shafiei@uantwerpen.be};}

\affil[+]{{\color{NCblue} milorad.milosevic@uantwerpen.be}.}
\date{}

\usepackage{bm}

\begin{document}
\maketitle

\begin{abstract}
Floquet engineering can induce topological phases, but spatially uniform illumination controls topology globally. Here we show that structured light can instead write and reconfigure real-space Chern textures in ultrathin topological-insulator films. For slowly varying, off-resonant fields that drive band-edge inversion, rotation and time-translation symmetries establish that the local Floquet topology depends only on the local optical intensity and degree of circular polarization, to all orders in the inverse-frequency expansion. This gives a direct, point-by-point mapping from the beam’s Stokes texture to the material’s Chern texture. Intensity sets the domain boundaries, while helicity selects the Chern sign; spatial mode composition, including orbital angular momentum, shapes the domain geometry through the resulting intensity and polarization fields. For Bi$_2$Se$_3$ films, vortex beams generate quantum anomalous Hall annuli bounded by counter-propagating chiral modes, whereas vector and full-Poincaré beams create adjacent domains of opposite Chern number joined along lines of linear polarization by pairs of co-propagating chiral channels. Relative phases and amplitudes of interfering modes provide additional control over domain positions and connectivity. Real-space topological markers and Floquet calculations beyond the high-frequency and local approximations validate this picture and identify the material and driving conditions required for optically reconfigurable topological interfaces.
\end{abstract}

\section*{Introduction\relax}

Periodic driving can endow quantum materials with band topology that has no equilibrium counterpart\cite{oka2009,kitagawa2011,lindner2011,okakitamura2019,rudner2020}. Circularly polarized light breaks time-reversal symmetry and opens masses at Dirac points\cite{oka2009,kitagawa2011,usaj2014,shafiei2024}, and Floquet--Bloch bands and light-induced anomalous Hall responses have been observed on topological insulator (TI) surfaces, in graphene and in layered semiconductors\cite{wang2013,mahmood2016,mciver2020,zhou2023,ito2023,merboldt2025,fragkos2025}. Related Floquet topological phases have been engineered with cold atoms and photons\cite{jotzu2014,rechtsman2013}. In nearly all of these settings, however, the drive acts as a global knob: a spatially uniform field changes the topology of the illuminated sample as a whole.

Structured light offers far more than a uniform field\cite{rubinsztein2017,forbes2021}. Its intensity, phase and polarization can be shaped on the micrometre scale with spatial light modulators, q-plates and metasurfaces\cite{marrucci2006,devlin2017}, producing beams that carry orbital angular momentum (OAM)\cite{allen1992}, spatially varying polarization\cite{zhan2009} and polarization singularities\cite{nye1987,dennis2009}, up to full-Poincar\'e beams and optical skyrmions whose polarization covers the entire Poincar\'e sphere\cite{beckley2010,gao2020,shen2024}. Transferring such optical textures to matter is an emerging theme, from vortex beams that print their profiles onto magnets\cite{fujita2017} to optical skyrmions mapped onto atomic ensembles\cite{mitra2025}. For Floquet topology, spatial modulation of the phase of a resonant drive was shown to bind counter-propagating modes at phase domain walls, without a change of the Chern number, and zero modes at vortices\cite{katan2013}; resonant optical vortices create Floquet vortex states, in which the azimuthal phase of the beam winds a resonant Rabi coupling much like a superconducting order parameter\cite{kim2022,massaro2025,walsh2026}; twisted light with linear polarization can open a Chern gap through its phase winding when the beam varies on the scale of a few lattice constants\cite{bhattacharya2022}; the radial profile of twisted circularly polarized light separates concentric regions with different Floquet invariants in graphene\cite{aich2024}; a sharp interface between counter-rotating, resonant beams on the gapless surface of a bulk TI binds chiral states\cite{calvo2015}; and optical-skyrmion beams were recently proposed to pattern topological and trivial regions on TI surface states\cite{mustonen2026}. %

\begin{figure*}[t]
\centering
\includegraphics[width=0.9\textwidth]{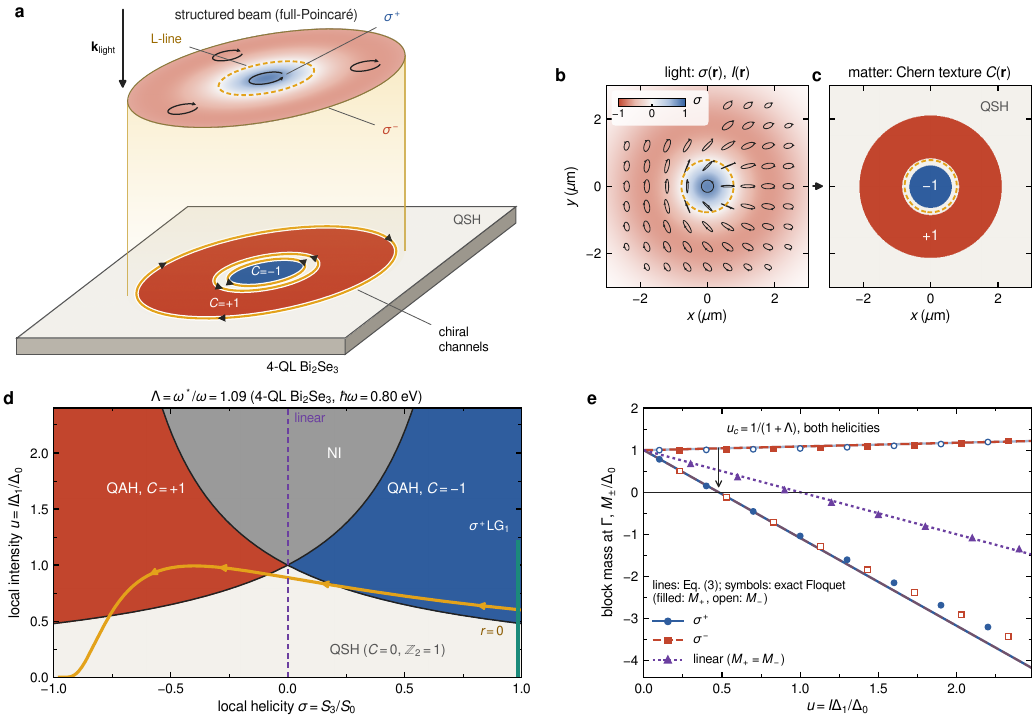}
\caption{\textbf{Structured light writes a real-space Chern texture.} \textbf{a},~Concept: a full-Poincar\'e beam, $\sigma^+\mathrm{LG}_0+\sigma^-\mathrm{LG}_1$ ($\mathrm{LG}_\ell$ being a Laguerre–Gaussian mode with orbital-angular-momentum index $\ell$), whose helicity changes from $\sigma^+$ at the centre to $\sigma^-$ outside across a ring of linear polarization (L-line), writes a $C=-1$ core and a $C=+1$ ring into a quantum spin Hall (QSH) film; the domain walls carry chiral channels (arrows). \textbf{b},~Helicity $\sigma(\mathbf{r})$ (colour) and intensity (brightness) of this beam (4-QL Bi$_2$Se$_3$, $\hbar\omega=0.80$\,eV, $a_+=\sqrt{0.6}\,\mathrm{LG}_0$ and $a_-=\sqrt2\,\mathrm{LG}_1$ with waist $w=2\,\upmu$m; Methods), with local polarization ellipses; dashed, L-line. \textbf{c},~Chern texture written by the beam, from equation~\eqref{eq:chern}. \textbf{d},~Universal phase diagram in the plane of local helicity $\sigma$ and dimensionless intensity $u=I\Delta_1/\Delta_0$ for $\Lambda=1.09$ (4-QL Bi$_2$Se$_3$, $\hbar\omega=0.80$\,eV). Gold curve, Stokes trajectory of the beam in \textbf{b} from $r=0$ outwards (arrows), ending at $\sigma\to-1$, $u\to0$; every crossing of a phase boundary is a domain wall in real space. Green line, trajectory of a circularly polarized vortex beam at $A=1.6A_c$ (Fig.~\ref{fig:vortex}). Dashed line, linear polarization. NI, normal insulator; QAH, quantum anomalous Hall insulator. \textbf{e},~Block masses at $\Gamma$ versus $u$. Lines, equation~\eqref{eq:heff}; symbols, exact Floquet quasienergies (21 harmonics), which deviate from equation~\eqref{eq:heff} at large $u$ by terms of order $v_{\mathrm F}^2I/\hbar^2\omega^2$. Time reversal maps $M_+(\sigma^+)$ onto $M_-(\sigma^-)$, so both helicities reach $u_c=1/(1+\Lambda)$.}
\label{fig:concept}
\end{figure*}

Previous studies have thus shown that particular structured beams can generate Floquet vortex states, concentric topological regions, or interface modes. What remains lacking is a general principle connecting the spatial intensity and polarization profiles of light onto a real-space topological texture, especially in time-reversal-symmetric systems where opposite helicities address distinct time-reversal-related Dirac sectors (see Supplementary Table~5 for a comparison of the mechanisms). Here we derive and validate such a principle for ultrathin topological-insulator films. For slowly varying, off-resonant fields that drive band-edge inversion, rotation and time-translation symmetries constrain the local Floquet topology to depend only on the optical intensity and degree of circular polarization, to all orders in the inverse-frequency expansion. The resulting universal four-phase diagram gives a simple writing rule: at each point, the beam’s local Stokes parameters select the local topological phase. Equivalently, the real-space Chern texture is the pullback of the phase diagram under the beam’s Stokes map. Helicity selects the sign of the Chern number, intensity determines whether a topological domain forms, and orbital angular momentum shapes the domains’ positions and connectivity through the resulting intensity and polarization fields. 

Exact angular-momentum-resolved spectra at the real scale, local Chern markers on a lattice, and exact Floquet calculations that go beyond both the high-frequency and local approximations confirm the picture for vortex beams, OAM superpositions, vector beams and full-Poincar\'e beams. Structured helicity textures produce adjacent domains with Chern numbers $C=+1$ and $C=-1$, with pairs of co-propagating chiral channels along the lines of linear polarization of the light. The relative phases and amplitudes of interfering modes provide further control over domain orientation and connectivity. Finally, we identify the beam's ponderomotive potential as the main competing effect and derive a Klein criterion that, together with substrate asymmetry, defines the material window for these channels. Together, these results establish structured light as a general route to writing and reconfiguring both Chern domains and their chiral channels.

\section*{Results}

\subsection*{Local Floquet theory in Stokes form}
The low-energy states of an ultrathin TI film are described by\cite{lu2010,shan2010,zhang2010}
\begin{equation}
H(\mathbf{k})=v_{\mathrm F}(k_x\sigma_y-k_y\sigma_x)\tau_z+(\Delta_0-\Delta_1k^2)\tau_x-Dk^2,
\label{eq:H}
\end{equation}
where $\sigma$ acts on spin, $\tau$ on the top and bottom surfaces, $\Delta_0-\Delta_1k^2$ is the hybridization between the surfaces and $-Dk^2$ the particle--hole asymmetry; structural inversion asymmetry, which adds $\tilde V\tau_z$, is discussed below. $H$ commutes with $\Pi=\sigma_z\tau_x$, and in the sectors $\Pi=s=\pm1$ it decomposes into two time-reversal-related Dirac blocks, $h_s(\mathbf{k})=v_{\mathrm F}(k_x\sigma_y-k_y\sigma_x)+s(\Delta_0-\Delta_1k^2)\sigma_z-Dk^2$, which we refer to below as the two partners. These blocks have Chern numbers $C_s=s$ for $\Delta_0,\Delta_1>0$. %
An insulating QSH phase additionally requires a global bulk gap. This condition is satisfied by the fitted parameter sets of 2--4-quintuple-layer (QL) Bi$_2$Se$_3$\ films (one QL is about 1\,nm thick)\cite{zhang2010}. The fitted 5-QL set has $|D|>\Delta_1$ and hence a high-momentum band overlap; it is treated below as a limitation of the continuum model, not as an insulating platform. The sign of $\Delta_0\Delta_1$ can also oscillate with thickness in some calculations\cite{liu2010}.

The film is illuminated at normal incidence by a monochromatic, spatially structured beam with in-plane vector potential 
$\mathbf{A}(\mathbf{r},t)=\mathrm{Re}[\bm{\mathcal{A}}(\mathbf{r})\mathrm{e}^{-\mathrm{i}\omega t}]$, $\bm{\mathcal{A}}=\sqrt2(a_+\hat{\mathbf{e}}_++a_-\hat{\mathbf{e}}_-)$, $\hat{\mathbf{e}}_\pm=(\hat{\mathbf{x}}\pm\mathrm{i}\hat{\mathbf{y}})/\sqrt2$. The complex amplitudes $a_\pm(\mathbf{r})$ of the $\sigma^\pm$ components carry photon spin $\pm\hbar$ along the film normal $\hat{\mathbf{z}}$. With minimal coupling $\mathbf{k}\to\mathbf{k}+e\mathbf{A}/\hbar$ (we set $e=\hbar=1$), the local drive enters through two Stokes parameters,
\begin{equation}
I(\mathbf{r})=\langle|\mathbf{A}|^2\rangle_t=|a_+|^2+|a_-|^2,\qquad S(\mathbf{r})=|a_+|^2-|a_-|^2\equiv\sigma(\mathbf{r})I(\mathbf{r}),
\label{eq:stokes}
\end{equation}
where $\sigma\in[-1,1]$ is the local degree of circular polarization, $\sigma=S_3/S_0$ (the normalized third Stokes parameter), whose sign, which we call the helicity, refers to the rotation sense of the field about $\hat{\mathbf{z}}$ (Methods). In SI units $I=e^2\langle|\mathbf{E}|^2\rangle/\hbar^2\omega^2$. Because equation~\eqref{eq:H} is invariant under rotations about $\hat{\mathbf{z}}$, a rotation combined with a time translation removes the phases of $a_+$ and $a_-$. The Floquet spectrum of a uniform drive therefore depends only on $I$ and $S$, up to a rotation of the momentum plane set by the orientation of the polarization ellipse, to all orders in $1/\omega$, and the local Floquet topology is a function of $I$ and $S$ alone (trigonal warping, absent from equation~\eqref{eq:H}, would add a weak dependence on the ellipse orientation).

\begin{figure*}[t]
\centering
\includegraphics[width=0.9\textwidth]{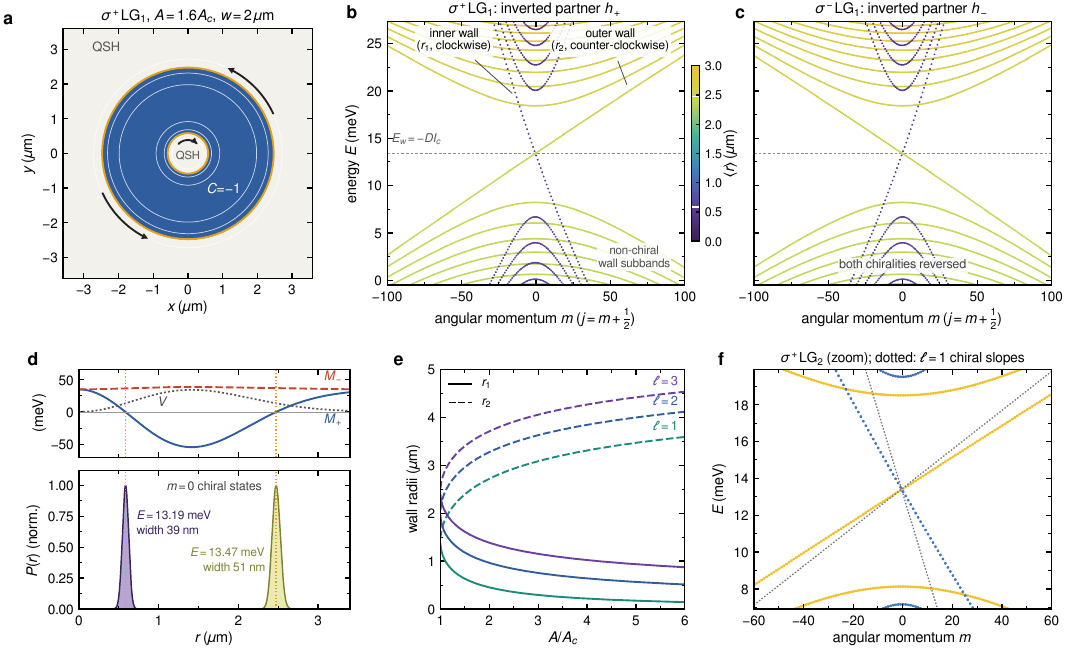}
\caption{\textbf{A circularly polarized vortex beam writes a quantum anomalous Hall annulus.} 4-QL Bi$_2$Se$_3$, $\hbar\omega=0.80$\,eV, $w=2\,\upmu$m, $A=1.6A_c$, including the ponderomotive potential and particle--hole asymmetry; symmetric encapsulation ($\tilde V=0$) is assumed. \textbf{a},~Chern texture written by $\sigma^+\mathrm{LG}_1$ (white, intensity contours); gold circles, walls $r_{1,2}$; arrows, propagation direction of the ring modes obtained from \textbf{b}. \textbf{b},~Exact spectrum of the inverted partner $h_+$ versus angular momentum $m$ (total $j=m+\tfrac12$), coloured by the mean radius $\langle r\rangle$ of each eigenstate (white marks on the colour bar, $r_1$ and $r_2$). Two chiral branches with opposite slopes cross the gap at $E_w$ (dashed); the parabolic branches are non-chiral wall subbands. \textbf{c},~Same for $\sigma^-\mathrm{LG}_1$: the other partner inverts and both chiralities reverse. \textbf{d},~Top: block masses $M_\pm(r)$ and ponderomotive potential $V(r)$. Bottom: radial probability $P(r)$ of the $m=0$ states of the inner and outer chiral branches (colours as in \textbf{b}). \textbf{e},~Wall radii versus $A/A_c$ for $\ell=1,2,3$ (solid, $r_1$; dashed, $r_2$). \textbf{f},~Zoom of the $\sigma^+\mathrm{LG}_2$ spectrum (colours as in \textbf{b}; $\langle r\rangle>3\,\upmu$m saturates); dotted lines, the $\ell=1$ chiral slopes, showing the OAM-controlled change of the level spacings.}
\label{fig:vortex}
\end{figure*}

For $\hbar\omega\gg\Delta_0$ and beams that vary slowly on the scale $\xi=\hbar v_{\mathrm F}/\Delta_0$ (8.4\,nm for 4\,QL), the leading (first) order of the high-frequency (van Vleck) expansion\cite{eckardt2015,bukov2015}, evaluated with the local field, gives (Methods and Supplementary Note~1)
\begin{equation}
\begin{gathered}
h_s^{\mathrm{eff}}=v_s(\mathbf{r})(k_x\sigma_y-k_y\sigma_x)+s\big[M_s(\mathbf{r})-\Delta_1k^2\big]\sigma_z+V(\mathbf{r})-Dk^2,\\
M_s=\Delta_0-\Delta_1I-s\frac{v_{\mathrm F}^2}{\hbar\omega}S,\qquad v_s=v_{\mathrm F}\Big(1-\frac{2s\Delta_1S}{\hbar\omega}\Big),\qquad V=-DI.
\end{gathered}
\label{eq:heff}
\end{equation}
The term $-\Delta_1I$ renormalizes the hybridization, which enters the two partners with opposite signs, and lowers both $M_s$. The Floquet commutator $\propto S$ instead acts as a Zeeman-like mass of the same sign in both partners: it lowers $M_s$ for the partner with $s=\sigma$ and raises it for the other, so that light of one helicity always inverts one partner first. Time reversal maps $(s,\sigma)\to(-s,-\sigma)$, so $\sigma^+$ and $\sigma^-$ light invert opposite partners at exactly the same threshold: helicity does not switch the transition on or off, it selects which partner inverts and hence the sign of the Chern number. We confirmed both statements with Fukui--Hatsugai--Suzuki Chern numbers\cite{fukui2005} of the four-band effective Hamiltonian, constructed from the Fourier components of the driven lattice Hamiltonian without assuming any block structure (Supplementary Table~1), and with exact Floquet quasienergies at $\Gamma$, where the driven problem reduces to a two-level system in a rotating field (Fig.~\ref{fig:concept}e and Methods). For linear polarization ($\sigma=0$) the two partners invert together, and the film undergoes a transition from the QSH state to a normal insulator (NI) with no net Chern number. The scalar $V(\mathbf{r})$ is the ponderomotive energy of the band electrons; it does not affect the masses but competes with them at domain walls, as discussed below.

\subsection*{A universal phase diagram and the writing rule}
With the dimensionless intensity $u=I\Delta_1/\Delta_0$ and $\Lambda=\omega^*/\omega$, where $\hbar\omega^*=v_{\mathrm F}^2/\Delta_1$, the masses become $M_\pm=\Delta_0[1-u(1\pm\sigma\Lambda)]$, and the local Chern number is
\begin{equation}
C(\mathbf{r})=\Theta[M_+(\mathbf{r})]-\Theta[M_-(\mathbf{r})].
\label{eq:chern}
\end{equation}
The $(\sigma,u)$ plane therefore contains four phases (Fig.~\ref{fig:concept}d): QSH (both $M_s>0$; $C=0$, $\mathbb{Z}_2=1$), quantum anomalous Hall (QAH) insulators with $C=-1$ ($M_+<0<M_-$) or $C=+1$ ($M_-<0<M_+$), and an NI (both $M_s<0$). Circularly polarized light ($|\sigma|=1$) drives the QSH$\to$QAH transition at $u_c=1/(1+\Lambda)$ for both helicities, with $C=-\sigma$. The crossover frequency $\omega^*$ acquires a simple meaning: for $\Lambda<1$ a second inversion at $u=1/(1-\Lambda)$ produces the NI, whereas for $\Lambda>1$ the second mass inversion does not occur at positive intensity within this leading-order effective model. Linear polarization drives QSH$\to$NI at $u=1$. The diagram depends on the material only through $\Lambda$. Related phase diagrams are known for uniformly driven QSH systems\cite{ezawa2013}; here the diagram serves as the local building block of a real-space texture.

Because equation~\eqref{eq:heff} is local, a structured beam writes the Chern texture $C(\mathbf{r})=C[u(\mathbf{r}),\sigma(\mathbf{r})]$: the pull-back of Fig.~\ref{fig:concept}d by the Stokes map $\mathbf{r}\mapsto(\sigma(\mathbf{r}),u(\mathbf{r}))$ of the beam (Fig.~\ref{fig:concept}a--c). Each beam traces a curve or covers a sheet in Stokes space, and each crossing of a phase boundary is a domain wall in real space, on which bulk--boundary correspondence places $|\Delta C|$ chiral channels. Two consequences are specific to structured light. First, on an L-line of the light field, where the polarization is linear ($\sigma=0$)\cite{nye1987,dennis2009}, the film is locally QSH ($u<1$) or NI ($u>1$). Because $\sigma$ changes sign across an L-line, a beam that is strong enough to invert on both sides flanks the L-line by $C=-1$ and $C=+1$ domains, so that the L-line carries two co-propagating chiral channels separated by a QSH or NI strip. Second, the intensity of interfering OAM modes depends on their relative phases and amplitudes, so domains can be translated, rotated and reconnected without changing the material or the photon energy.

Corrections to equation~\eqref{eq:heff} from the spatial variation of the field are of relative order $\Delta_1/\hbar v_{\mathrm F} w=1.7\times10^{-4}$ for a beam waist $w=2\,\upmu$m (Supplementary Note~1). At this order, the only correction that depends on the phase of $\bm{\mathcal{A}}$, and hence on the azimuthal phase of an OAM beam, couples the electron momentum to the optical current density $\mathrm{Im}[(\bm{\mathcal{A}}^*\!\cdot\nabla)\bm{\mathcal{A}}]$; for the beams considered here it is below $10^{-3}$\,meV. Thus, OAM shapes the written topology predominantly through the spatial Stokes fields it generates, rather than through its azimuthal phase itself.

\subsection*{Vortex beams write quantum anomalous Hall annuli}
For a circularly polarized Laguerre--Gaussian beam $\mathrm{LG}_\ell$, $u(r)\propto(2r^2/w^2)^{|\ell|}\mathrm{e}^{-2r^2/w^2}$ and $\sigma=\pm1$, so the beam traces a vertical segment in Fig.~\ref{fig:concept}d. Above the critical peak amplitude $A_c$, at which the peak intensity reaches $u_c$, the annulus $r_1<r<r_2$ in which $u>u_c$ becomes a QAH insulator embedded in the QSH film (Fig.~\ref{fig:vortex}a). Both walls are intensity contours across which the inverted partner changes its Chern number by one. Each wall binds one chiral mode, and the two modes counter-propagate because the walls have opposite orientation.

We computed the exact spectra of equation~\eqref{eq:heff} for 4-QL Bi$_2$Se$_3$\ driven at $\hbar\omega=0.80$\,eV (wavelength 1550\,nm, $\Lambda=1.09$) by a $\sigma^+\mathrm{LG}_1$ beam with $w=2\,\upmu$m and $A=1.6A_c$, including the velocity texture, the ponderomotive potential and particle--hole asymmetry; rotational symmetry makes the total angular momentum $j=m+\tfrac12$ a good quantum number (Methods). Here and in Figs.~\ref{fig:mosaic}--\ref{fig:floquet} the film is assumed to be symmetrically encapsulated ($\tilde V=0$). Two chiral branches cross the gap of the inverted partner at the wall energy $E_w=-DI_c=13.4$\,meV, with angular group velocities $\partial E/\partial m=-0.45$ and $+0.106$\,meV per unit of $m$ (Fig.~\ref{fig:vortex}b). They are localized at $r_1=0.58\,\upmu$m and $r_2=2.47\,\upmu$m with root-mean-square widths of 39 and 51\,nm (Fig.~\ref{fig:vortex}d), and their velocities agree with $\tilde v(1-\kappa^2)^{1/2}/r_{1,2}$ to within 0.6\%, where $\tilde v$ is the renormalized velocity of equation~\eqref{eq:heff} at the wall and $\kappa$ is the Klein ratio defined below. Because the walls are smooth, they also bind non-chiral subbands, which start 6.6\,meV (inner wall) and 5.0\,meV (outer wall) from $E_w$ and bound a purely chiral window. Reversing the helicity inverts the other partner: the annulus becomes $C=+1$ and both chiralities reverse (Fig.~\ref{fig:vortex}c).

The OAM moves and reshapes the annulus. Its intensity maximum sits at $r_{\max}=w\sqrt{|\ell|/2}$, and at $A=3.5A_c$ the aspect ratio $r_2/r_1$ drops from 12.9 ($\ell=1$) to 5.4 and 3.9 ($\ell=2,3$; Fig.~\ref{fig:vortex}e). This sets the chiral level spacings $\tilde v(1-\kappa^2)^{1/2}/r_{1,2}$, which are a spectroscopic fingerprint of the written geometry (Fig.~\ref{fig:vortex}f).

\subsection*{Complex structured light writes Chern patterns}
\begin{figure*}[t]
\centering
\includegraphics[width=0.9\textwidth]{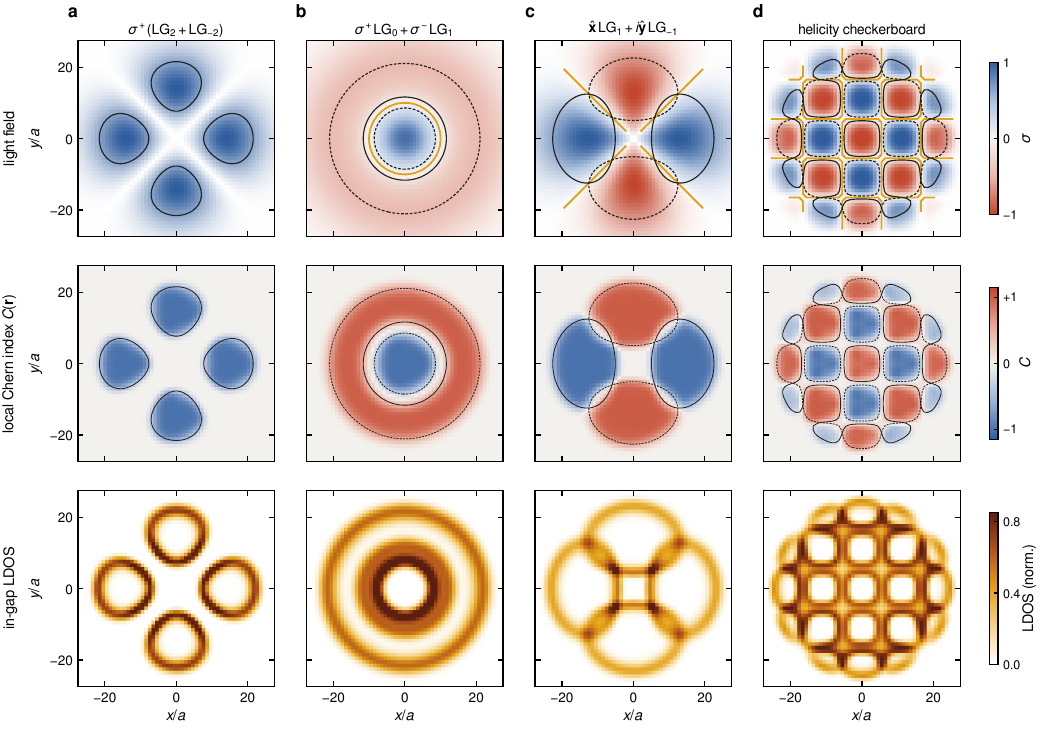}
\caption{\textbf{Complex structured light writes Chern patterns.} Exact lattice calculations on a $64\times64$ flake ($w/\xi=20$--$30$, $\Lambda=1.09$). Columns: \textbf{a},~co-polarized petal beam; \textbf{b},~full-Poincar\'e beam; \textbf{c},~helicity pinwheel; \textbf{d},~helicity checkerboard. Top row: helicity $\sigma(\mathbf{r})$ (colour) and intensity (brightness); black solid and dashed lines (also in the middle row), walls $M_+=0$ and $M_-=0$ predicted by equation~\eqref{eq:chern}; gold lines, L-lines. Middle row: Kitaev's local Chern index $C(\mathbf{r})$ of the occupied states of both partners. Bottom row: local density of states within the gap ($|E|<0.2t$; colour scale saturated at 0.85 of the maximum). Lengths in units of the lattice constant $a$ ($\xi=0.67a$); a four-site rim is omitted to hide the physical edge of the flake.}
\label{fig:mosaic}
\end{figure*}

Figure~\ref{fig:mosaic} demonstrates the writing rule for four beams of increasing complexity: a co-polarized petal beam $\sigma^+(\mathrm{LG}_2+\mathrm{LG}_{-2})$; a full-Poincar\'e beam\cite{beckley2010,gao2020} $\sigma^+\mathrm{LG}_0+\sigma^-\mathrm{LG}_1$; a helicity pinwheel $\hat{\mathbf{x}}\,\mathrm{LG}_1+\mathrm{i}\hat{\mathbf{y}}\,\mathrm{LG}_{-1}$, whose intensity is a uniform ring while $\sigma=\cos2\varphi$; and a uniform-intensity helicity checkerboard. For each beam we diagonalize a lattice regularization of equation~\eqref{eq:heff} on a $64\times64$ flake, with beam waists of 20--30 $\xi$ (an order of magnitude below the experimental $w/\xi\approx240$), and map the topology of the occupied states of both partners with Kitaev's local Chern index\cite{kitaev2006}, together with the local density of states (LDOS) near the gap centre (Methods). In every case the index reproduces the predicted domain pattern: $C=-1$ petals; a $C=-1$ core and a $C=+1$ ring; four alternating sectors; and a $C=\pm1$ checkerboard. Farther than $4a$ from the predicted walls, the index deviates from the prediction by less than 0.003 for the petal, full-Poincar\'e and pinwheel beams (it reaches 0.99 along the centre of the narrow $C=+1$ ring of the full-Poincar\'e beam), and it reaches $|C|=0.88$--0.99 in the checkerboard squares, whose width (about $10a$) is comparable to the diameter of the disk over which the index is evaluated (Supplementary Table~4). In-gap states sit on exactly these walls. The helicity textures (Fig.~\ref{fig:mosaic}b--d) cannot be produced by intensity patterning alone: they place domains of opposite Chern number side by side, with $|\Delta C|=2$ across every L-line. In the lattice model, the index remains quantized in the presence of time-reversal-symmetric on-site disorder comparable to the local bulk gaps of the written domains (Supplementary Fig.~3 and Supplementary Table~4).

\subsection*{L-lines carry co-propagating channel pairs}
For the full-Poincar\'e beam, $\sigma$ runs from $+1$ at the centre to $-1$ outside and vanishes on a circular L-line (Fig.~\ref{fig:concept}b). Its Stokes trajectory crosses three phase boundaries (gold curve in Fig.~\ref{fig:concept}d), which produces a $C=-1$ core, a $C=+1$ ring and a QSH exterior, separated by a QSH region when $u<1$ on the L-line (Figs.~\ref{fig:concept}c and \ref{fig:anatomy}a) or by an NI region when $u>1$ (Fig.~\ref{fig:mosaic}b). At the real scale (4\,QL, $w=2\,\upmu$m) the walls lie at 0.63\,$\upmu$m ($h_+$), 0.84\,$\upmu$m and 2.11\,$\upmu$m ($h_-$). The exact spectra (Fig.~\ref{fig:anatomy}b) show one chiral branch per wall, centred at the local ponderomotive energy $V(r_{\mathrm{wall}})=22.9$, 25.7 and 15.3\,meV. The two branches that flank the L-line belong to opposite partners but have the same sign of angular group velocity ($+0.39$ and $+0.34$\,meV per unit of $m$), so they co-propagate, whereas the outer branch counter-propagates ($-0.12$\,meV). The separation of the co-propagating pair is set by the width of the region and is tuned by the beam power (Fig.~\ref{fig:anatomy}c): at the power $p^*$ at which the intensity on the L-line reaches $u=1$, the pair merges into a single wall with $|\Delta C|=2$, and above $p^*$ it reopens around an NI region.

\subsection*{Optical reconfiguration of domains and networks}
\begin{figure*}[t]
\centering
\includegraphics[width=\textwidth]{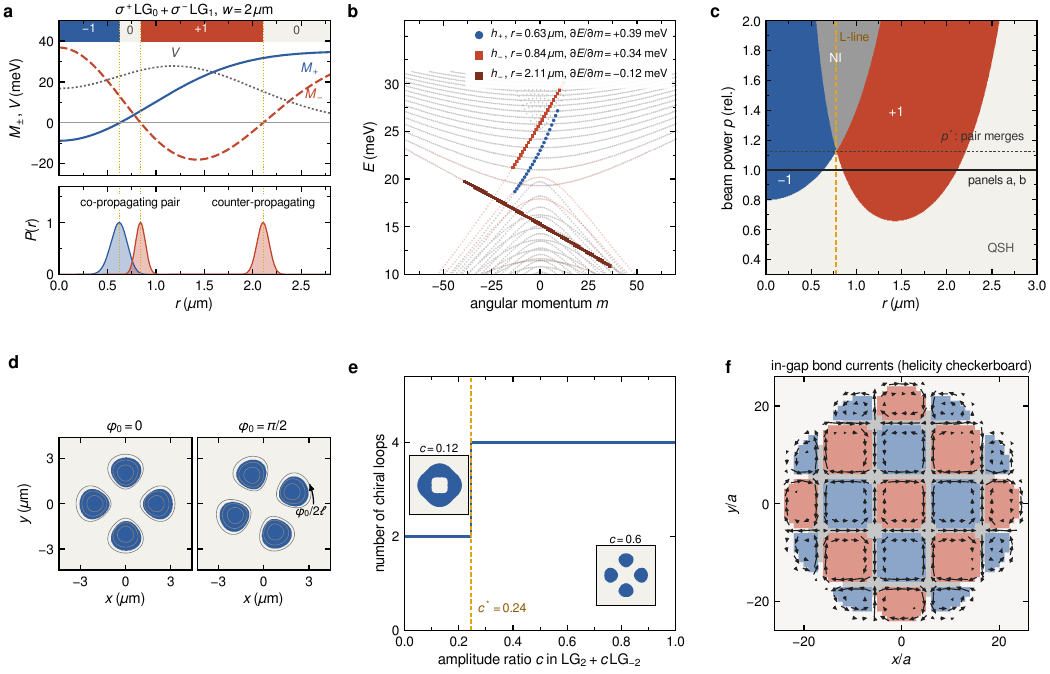}
\caption{\textbf{Channel anatomy and optical reconfiguration.} \textbf{a},~Full-Poincar\'e beam of Fig.~\ref{fig:concept}b at the real scale (4-QL Bi$_2$Se$_3$, $\hbar\omega=0.80$\,eV, $w=2\,\upmu$m). Top: block masses $M_\pm(r)$, ponderomotive potential $V(r)$ and Chern profile (top strip); dotted, walls. Bottom: radial probability of the $m=0$ chiral state of each wall (blue, $h_+$; red, $h_-$). \textbf{b},~Exact spectra of both partners near the walls. Bold symbols, chiral branches ($h_+$, circles; $h_-$, squares) with their angular group velocities $\partial E/\partial m$ between $m=-1$ and $0$; faint coloured dots, non-chiral wall subbands; grey, states not bound to a wall. The two branches flanking the L-line co-propagate; the outer branch counter-propagates. \textbf{c},~Chern texture versus radius and relative beam power $p$ (both amplitudes scaled by $\sqrt p$; $p=1$ in \textbf{a},\textbf{b}). The co-propagating pair merges on the L-line at $p^*=1.12$ and reopens around an NI region above it. \textbf{d},~Rotation of a four-petal pattern, $\sigma^+(\mathrm{LG}_2+\mathrm{e}^{\mathrm{i}\varphi_0}\mathrm{LG}_{-2})$, by the relative phase $\varphi_0$ (equation~\eqref{eq:chern}, $u_{\mathrm{pk}}=1.3$, $w=2\,\upmu$m; grey lines, intensity contours at 25, 50 and 75\% of the maximum). \textbf{e},~Number of chiral loops versus the amplitude ratio $c$ in $\mathrm{LG}_2+c\,\mathrm{LG}_{-2}$; insets, the written domains below and above $c^*=0.24$. \textbf{f},~Bond currents of in-gap states ($-0.2t<E<0$) for the helicity checkerboard of Fig.~\ref{fig:mosaic}d, on the Chern texture of equation~\eqref{eq:chern} (blue, $C=-1$; red, $C=+1$; grey, NI).}
\label{fig:anatomy}
\end{figure*}

Interference between OAM modes provides continuous and discrete control. For $\sigma^+(\mathrm{LG}_\ell+c\,\mathrm{e}^{\mathrm{i}\varphi_0}\mathrm{LG}_{-\ell})$ the $2|\ell|$ petals rotate rigidly by $\varphi_0/2|\ell|$ (Fig.~\ref{fig:anatomy}d). The amplitude ratio $c$ changes the topology of the domain pattern itself. For $c<c^*$, with $(1-c^*)/(1+c^*)=[(1+\Lambda)u_{\mathrm{pk}}]^{-1/2}$, where $u_{\mathrm{pk}}$ is the peak intensity, the written region is a connected annulus bounded by two chiral loops; for $c>c^*$ it splits into $2|\ell|$ islands bounded by $2|\ell|$ loops (Fig.~\ref{fig:anatomy}e). The number of chiral loops thus jumps at a threshold set by an optical amplitude ratio. In the helicity checkerboard, the bond currents of in-gap states circulate counter-clockwise around $C=-1$ squares and clockwise around $C=+1$ squares, so that co-propagating channel pairs form a network along the L-lines (Fig.~\ref{fig:anatomy}f). Such a network is an optically rewritable chiral network of the Chalker--Coddington type\cite{chalker1988}, with two channels per link, whose links and nodes can be displaced by moving the polarization pattern.

\subsection*{Beyond the local high-frequency description}
\begin{figure*}[t]
\centering
\includegraphics[width=0.9\textwidth]{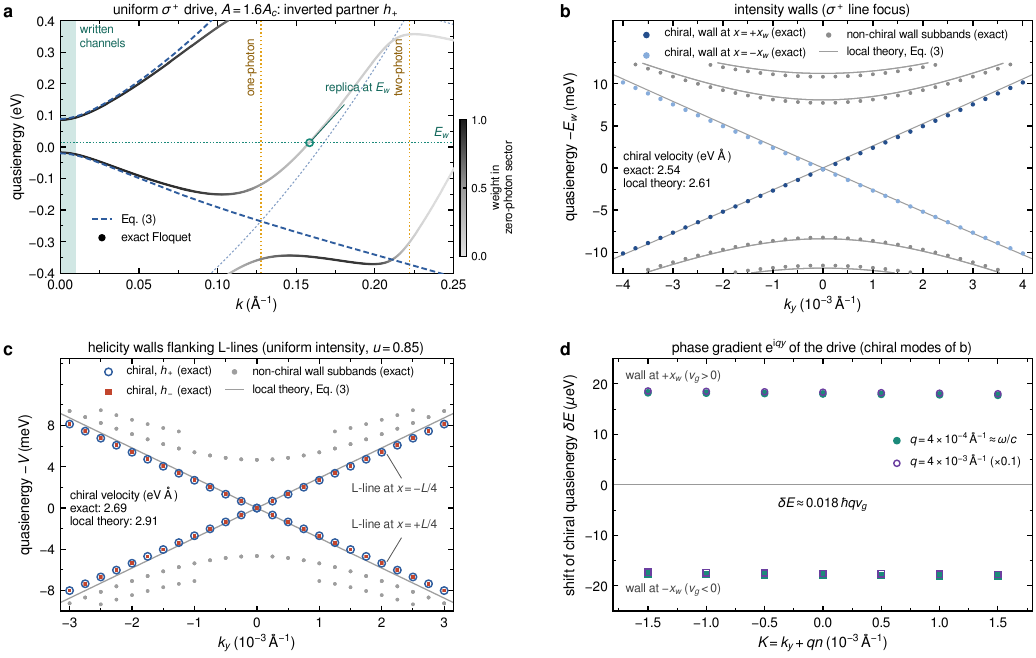}
\caption{\textbf{Exact Floquet calculations beyond the local high-frequency description.} 4-QL Bi$_2$Se$_3$, $\hbar\omega=0.80$\,eV, $\tilde V=0$, particle--hole asymmetry included. \textbf{a},~Quasienergy bands of the inverted partner under a uniform $\sigma^+$ drive ($A=1.6A_c$): exact Floquet (symbols, shaded by their weight in the zero-photon sector) and equation~\eqref{eq:heff} (dashed; thin dashed, the same bands shifted by $\pm\hbar\omega$). Dotted gold lines, one- and two-photon resonances of the dressed bands; teal shading, momenta of the written channels; teal dotted line and circle, wall energy $E_w$ and the momentum at which a folded replica band reaches it. \textbf{b},~Exact Floquet spectrum of two walls written by a $\sigma^+$ line focus, $A(x)=1.6A_c\cos^8(\pi x/L)$ with $L=4\,\upmu$m (walls at $x=\pm x_w$, $x_w=0.43\,\upmu$m): chiral modes (dark and light blue, localized at $x=+x_w$ and $-x_w$) and non-chiral wall subbands (grey), compared with the local theory (lines). \textbf{c},~Exact Floquet spectrum of a helicity texture of uniform intensity ($u=0.85$, $L=8\,\upmu$m; Methods), measured from $V=-DI$: on each L-line, the chiral modes of $h_+$ (circles) and $h_-$ (squares), localized at the two walls that flank it, are degenerate by mirror symmetry and co-propagate; the oppositely oriented L-line carries the reversed pair. Grey, non-chiral wall subbands (exact) and the local theory. \textbf{d},~Shift of the chiral quasienergies of \textbf{b} when a phase gradient $\mathrm{e}^{\mathrm{i} qy}$ is imposed on the drive, at fixed $K=k_y+qn$ ($n$, photon number), for $q=4\times10^{-4}\,\text{\AA}^{-1}\approx\omega/c$ (filled) and $q=4\times10^{-3}\,\text{\AA}^{-1}$ (open, multiplied by 0.1); circles and squares, walls at $+x_w$ and $-x_w$.}
\label{fig:floquet}
\end{figure*}

Equation~\eqref{eq:heff} rests on two approximations: the leading order of the high-frequency expansion and the local-field approximation. We tested both with exact Floquet calculations in Sambe space, which keep all photon harmonics and treat the spatial structure of the drive exactly in a plane-wave basis (Methods). Figure~\ref{fig:floquet}a shows the exact quasienergy bands of the inverted partner under a uniform $\sigma^+$ drive with $A=1.6A_c$. Near $\Gamma$ they follow equation~\eqref{eq:heff}; the exact gap closes 1.2\% below the leading-order threshold intensity (Methods). At $|\mathbf{k}|\approx0.13\,\text{\AA}^{-1}$ the one-photon resonance opens dynamical gaps, and folded replica bands reach the wall energy only at $|\mathbf{k}|\gtrsim0.15\,\text{\AA}^{-1}$, more than ten times the momentum content of the written channels. Because a beam that varies on the micrometre scale transfers momenta of order $1/w\sim10^{-4}\,\text{\AA}^{-1}$, its coupling between the channels and these resonant states is exponentially small. Short-range scatterers, phonons and film edges do supply such momenta; they can couple the channels to the replica states, which carry 20\% of their weight in the zero-photon sector at $E_w$, and thus limit the channel lifetime. This is generic for Floquet topological phases of materials whose bands support resonances, and, like the occupation of the Floquet bands, depends on dissipation\cite{dehghani2014,seetharam2015}.

We then wrote two straight walls with a $\sigma^+$ line focus and computed the exact Floquet spectrum without any local approximation (Fig.~\ref{fig:floquet}b). Each wall carries one chiral mode, and the two counter-propagate. The exact chiral velocity, 2.54\,eV\,\AA, is 2.7\% below that of the local theory, 2.61\,eV\,\AA. The difference is the next-order renormalization of the Dirac velocity, $\mathcal{O}(v_{\mathrm F}^2I_c/\hbar^2\omega^2)\approx2\%$: with the exact Floquet velocity of the uniformly driven film at the wall intensity, $\tilde v(1-\kappa^2)^{1/2}$ reproduces the exact chiral velocity to 0.4\%. The modes carry 97--98\% of their weight in the zero-photon sector, and the spectra are converged to better than $10^{-6}$\,meV in the number of harmonics and in the plane-wave cutoff (Supplementary Fig.~4). For a helicity texture of uniform intensity, the exact spectrum contains two chiral modes per L-line, one from each partner, which co-propagate (Fig.~\ref{fig:floquet}c), as predicted by the writing rule; their velocity likewise equals the exact Floquet velocity at the Stokes parameters of the walls (Supplementary Note~6). Finally, we added a phase gradient $\mathrm{e}^{\mathrm{i} qy}$ to the drive, the local analogue of the azimuthal phase of an OAM beam. It merely shifts the chiral quasienergies by a Doppler-type amount, $\delta E\approx0.018\,\hbar qv_g$, linear in $q$ and opposite for counter-propagating modes (Fig.~\ref{fig:floquet}d). For the largest phase gradient of a propagating beam, $q\approx\omega/c$, this is 18\,$\upmu$eV, three orders of magnitude below the gap, and the channels themselves are unchanged: the phase of the light does not affect the written topology.

\subsection*{Ponderomotive Klein criterion and the material window}
\begin{figure*}[t]
\centering
\includegraphics[width=\textwidth]{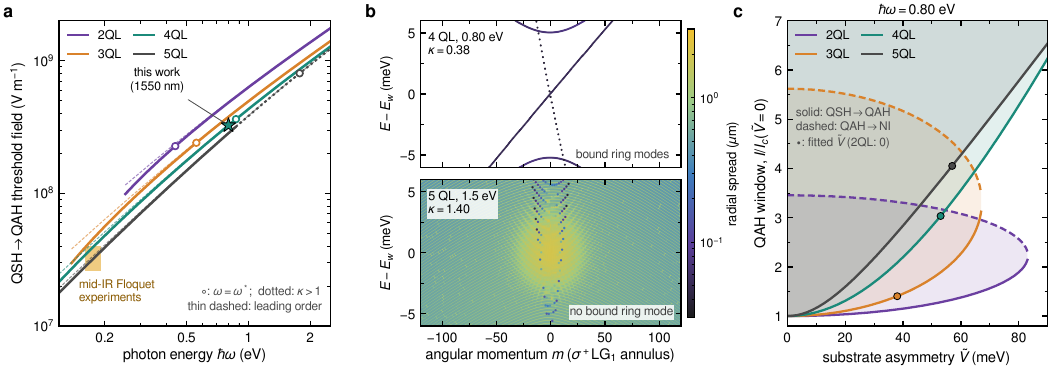}
\caption{\textbf{The material and frequency window.} \textbf{a},~QSH$\to$QAH threshold field for circularly polarized light versus photon energy for 2--5\,QL Bi$_2$Se$_3$, from the exact $\Gamma$-point solution, shown where the drive is off-resonant at $\Gamma$ ($\hbar\omega>2\Delta_0$); solid where the Klein criterion $\kappa<1$ holds, dotted where it fails; thin dashed, leading order. Open circles, $\omega=\omega^*$; star, operating point of this work; shaded box, fields and photon energies of mid-infrared Floquet experiments\cite{mahmood2016,mciver2020}. \textbf{b},~Klein criterion: exact spectra of the inverted partner of a $\sigma^+\mathrm{LG}_1$ annulus, coloured by the radial spread of each eigenstate and measured from the wall energy $E_w$. Top, 4\,QL at 0.80\,eV ($\kappa=0.38$, $A=1.6A_c$): the ring modes are bound. Bottom, 5\,QL at 1.5\,eV ($\kappa=1.40$, $A=2A_c$): no bound ring mode survives. \textbf{c},~Window of the QAH phase for circularly polarized light versus substrate asymmetry $\tilde V$ at $\hbar\omega=0.80$\,eV, in units of the threshold at $\tilde V=0$; symbols, fitted $\tilde V$ of ref.~\cite{zhang2010}.}
\label{fig:window}
\end{figure*}

Particle--hole asymmetry leaves the masses unchanged, but it adds the ponderomotive potential $V(\mathbf{r})=-DI(\mathbf{r})$ to equation~\eqref{eq:heff}, with $D<0$ for Bi$_2$Se$_3$\ films\cite{zhang2010}. For circularly polarized beams all walls lie on the same intensity contour, so $V$ shifts all channels rigidly, by $-DI_c=13.4$\,meV for our parameters. Across a wall, however, $V$ varies on the same length scale as the mass. At fixed momentum along the wall, the linearized wall problem maps onto graphene in crossed electric and magnetic fields\cite{lukose2007}. By the same Lorentz-boost argument, a wall binds states only if the mass gradient dominates, $|\nabla V|<|\nabla M_s|$, and the chiral velocity is reduced by $(1-\beta^2)^{1/2}$ with $\beta=|\nabla V|/|\nabla M_s|$ (Methods). For circularly polarized light $\beta$ reduces to the Klein ratio
\begin{equation}
\kappa\equiv\frac{|D|}{\Delta_1+v_{\mathrm F}^2/\hbar\omega}<1,
\label{eq:klein}
\end{equation}
independent of the beam profile. Equation~\eqref{eq:klein} holds at all frequencies for 2--4\,QL, where $|D|<\Delta_1$, whereas for 5\,QL it holds only below $\hbar\omega\simeq0.86$\,eV (Fig.~\ref{fig:window}a). For walls of vector beams the helicity gradient also enters $\nabla M_s$, so $\beta$ must be evaluated wall by wall: for the full-Poincar\'e beam of Fig.~\ref{fig:anatomy}a, $\beta=0.58$, 0.20 and 0.48, and the exact angular velocities follow $\tilde v(1-\beta^2)^{1/2}/r$ to within 3\%. At $\hbar\omega=1.5$\,eV, where $\kappa=1.40$ for 5\,QL, the exact ring modes indeed delocalize over the beam (Fig.~\ref{fig:window}b and Supplementary Fig.~1), whereas for 4\,QL at 1550\,nm ($\kappa=0.38$) they remain sharply bound.

Substrate-induced inversion asymmetry, $\tilde V\tau_z$ (ref.~\cite{zhang2010}), couples the partners. Time reversal still enforces $C(-\sigma)=-C(\sigma)$, but the onset of the QAH phase moves to $(v_{\mathrm F}^2/\hbar\omega)|S|=[(\Delta_0-\Delta_1I)^2+\tilde V^2]^{1/2}$ (Methods), which we confirmed with four-band Chern numbers. For 4-QL films with the fitted $\tilde V=53$\,meV of ref.~\cite{zhang2010} this triples the threshold intensity ($\times3.0$ at leading order, $\times3.3$ from the exact $\Gamma$-point solution; Fig.~\ref{fig:window}c). Below the onset the direct gap of the effective Hamiltonian also closes and reopens on a ring around $\Gamma$ (at $I\approx0.6I_{\mathrm{th}}$), without a change of $C$. Symmetric encapsulation, or electrostatic compensation of $\tilde V$ (ref.~\cite{lu2010}), removes both penalties.

\section*{Discussion}
The mechanism identified here differs qualitatively from Floquet vortex states\cite{kim2022,massaro2025,walsh2026}. There, a resonant drive couples two bands, and the azimuthal phase of the beam winds the resulting Rabi coupling, much like the order parameter of a superconducting vortex; the outcome is a set of bound states in the vortex core. Here the drive is off-resonant near the band edge, its phase drops out of the local theory, and what the beam writes are extended topological phases with chiral channels at their boundaries. The OAM acts through the Stokes fields it creates, which is why vector and full-Poincar\'e beams, whose polarization varies in space, write configurations---adjacent $C=\pm1$ domains and co-propagating channel pairs on L-lines---that no intensity pattern of circularly polarized light can produce. The mechanism also differs from intensity partitioning by twisted circularly polarized light\cite{aich2024}, from sharp interfaces between resonant counter-rotating beams on gapless TI surfaces\cite{calvo2015} and from phase-modulated drives\cite{katan2013}: here the helicity texture of a single smooth beam selects opposite Chern numbers in a time-reversal-symmetric film, and its polarization singularities become pairs of co-propagating channels. The resulting chiral channels are the optical counterpart of the domain-wall modes of magnetic topological insulators\cite{chang2013,yasuda2017}, but they are written, moved and erased by light, and their sign, number, position and connectivity are set by the polarization topology of the beam.

For 4-QL Bi$_2$Se$_3$\ at $\lambda=1550$\,nm, the threshold $u_c$ corresponds to an in-plane field of $E_c=3.3\times10^8$\,V\,m$^{-1}$ at the film, or 28\,GW\,cm$^{-2}$ for circularly polarized light in vacuum; on a substrate of refractive index $n_s$ the incident intensity must be larger by $(1+n_s)^2/4$ (about 1.9 for sapphire, neglecting the small sheet conductance of the film). The textures shown here use peak intensities of 2.1--2.7\,$I_c$ (59--77\,GW\,cm$^{-2}$ in vacuum, about 6--8\,mJ\,cm$^{-2}$ for a 100-fs pulse). Fields of this magnitude, $\sim3\times10^8$\,V\,m$^{-1}$, have been applied to Bi$_2$Se$_3$\ in high-harmonic-generation experiments\cite{baykusheva2021}, although at lower photon energies. At telecom wavelengths, interband absorption and the associated heating may pose a significant experimental constraint. Using the optical sheet conductance of the two surface Dirac cones, $e^2/8\hbar$, we estimate an absorption of approximately 1\% in free space. Under the assumed pulse and thermal conditions, a 100-fs pulse at $2.5I_c$ would deposit an absorbed fluence of approximately $0.08\,\mathrm{mJ\,cm^{-2}}$ (about 200\,J\,cm$^{-3}$), potentially raising the temperature of a 4-nm film by more than 100 K before substantial heat transfer to the substrate. Additional absorption through quantum-well subbands could further increase this heating. These estimates highlight the need to balance Floquet-band formation, which requires several optical cycles, against absorption and thermal dissipation; low repetition rates may help mitigate cumulative heating.
The mid-infrared is more favourable, because the threshold field decreases as $\omega^{3/2}$ at low frequency (at leading order; Fig.~\ref{fig:window}a). At the photon energies of existing mid-infrared Floquet experiments\cite{mahmood2016,mciver2020}, 0.16--0.19\,eV, the exact $\Gamma$-point threshold of 4-QL films is 3.4--4.4$\times10^7$\,V\,m$^{-1}$, comparable to the fields used there (2.6--4$\times10^7$\,V\,m$^{-1}$); textures such as those shown here require peak fields 1.4--1.6 times the threshold. This corresponds to 0.3--0.5\,GW\,cm$^{-2}$, almost two orders of magnitude below the intensity required at 1550\,nm, and the Klein ratio drops to $\kappa\approx0.13$. The price is a diffraction-limited waist of several micrometres, which only enlarges the written domains. Domain sizes are set by the beam (a waist of 2\,$\upmu$m at 1550\,nm requires a numerical aperture of only $\approx0.25$). At 1550\,nm the walls have r.m.s.\ widths of 39--51\,nm, and the larger mid-infrared waists only widen them, so the gradient expansion is well controlled in both regimes; in the mid-infrared the high-frequency expansion is replaced by the exact $\Gamma$-point solution. There the drive is strong ($v_{\mathrm F}A/\hbar\omega\approx0.6$ in the written domains), and exact Floquet calculations show that folded replica bands reach the wall energy at $|\mathbf{k}|\approx0.05\,\text{\AA}^{-1}$ instead of $0.16\,\text{\AA}^{-1}$; this is still several times the momentum content of the written channels, which remain decoupled from the resonant states (Supplementary Note~11 and Supplementary Table~6). As on the gapless surfaces of bulk topological insulators\cite{wang2013,mahmood2016}, the drive is resonant at finite momentum; what matters for the written topology is that the inversion at $\Gamma$ is off-resonant, which the exact calculations of Fig.~\ref{fig:floquet} confirm, whereas the occupation of the Floquet bands depends on dissipation and on the pulse protocol\cite{dehghani2014,seetharam2015}.

Time- and space-resolved photoemission, for instance momentum microscopy\cite{fragkos2025}, can image the local band inversion and the helicity-reversed band structure of the written domains. Ultrafast on-chip transport\cite{mciver2020} can detect the anomalous Hall response of an annulus, which reverses sign with helicity; our calculations establish the topology and boundary spectrum of the driven bands, whereas the magnitude of the measured Hall response, and whether it is quantized, depend in addition on the nonequilibrium occupation of the Floquet states\cite{dehghani2014,seetharam2015}, and the Chern sign of each domain can be read out through the propagation direction of its channels, as in domain-wall transport in magnetic topological insulators\cite{yasuda2017}. Because the construction relies only on the structure of equation~\eqref{eq:H}, it applies to other two-dimensional QSH insulators of the Bernevig--Hughes--Zhang type\cite{bhz2006}, for which the phase diagram again depends on the single ratio $\Lambda$. The ponderomotive Klein criterion and substrate asymmetry define the material window, favoring symmetrically encapsulated 2–4 QL films. More broadly, the Stokes pull-back turns the toolbox of singular optics, vortices, L-lines, full-Poincar\'e beams and optical skyrmion lattices, into a toolbox for rewritable topological circuitry with single and double chiral channels, reconfigurable connectivity and network geometries. 

\section*{Methods}

\subsection*{Model and parameters}
We use the thin-film model of equation~\eqref{eq:H} with parameters fitted by Zhang et al.\cite{zhang2010} to photoemission spectra of 2--5-QL Bi$_2$Se$_3$\ films ($\Delta_0=\Delta/2$, $\Delta_1=B$; Table~\ref{tab:par}). The 2--4-QL parameter sets are globally gapped in this model; the fitted 5-QL set has $|D|>\Delta_1$ and a high-momentum band overlap, so conclusions requiring a globally insulating bulk are not inferred from that set. The main-text calculations use 4\,QL and $\hbar\omega=0.80$\,eV. In the Chern-number convention used throughout, $C=(2\pi)^{-1}\int\mathrm{d}^2k\,\Omega(\mathbf{k})$, with the Berry curvature $\Omega=\mathrm{i}(\langle\partial_{k_x}u|\partial_{k_y}u\rangle-\langle\partial_{k_y}u|\partial_{k_x}u\rangle)$ summed over occupied bands\cite{tknn1982,xiao2010}; $\sigma^+$ denotes $\mathbf{A}(t)=A(\cos\omega t,\sin\omega t)$, which rotates counter-clockwise when viewed from $+\hat{\mathbf{z}}$. This definition refers to the rotation sense in the film plane and does not depend on the propagation direction; for light incident from above (propagating along $-\hat{\mathbf{z}}$, as in Fig.~\ref{fig:concept}a), $\sigma^+$ has negative optical helicity. In this convention the regularized undriven blocks have $C_\pm=\pm1$ when the occupied bands are globally gapped; $\sigma^\pm$ light gives $C=\mp1$, and the thresholds of the two helicities coincide. Linear polarization gives $C=0$ at all amplitudes. Only $|C|$ and the relative sign between helicities are convention independent. Laguerre--Gaussian modes are normalized as $\mathrm{LG}_\ell=(\sqrt2r/w)^{|\ell|}\mathrm{e}^{-r^2/w^2}\mathrm{e}^{\mathrm{i}\ell\varphi}$, and the amplitudes $a_\pm$ are given in units of $(\Delta_0/\Delta_1)^{1/2}$, so that $|a_+|^2+|a_-|^2=u$; vortex beams are specified by their peak amplitude $A=I_{\mathrm{pk}}^{1/2}$.

\begin{table*}
\centering
\caption{\textbf{Parameters of $n$-QL Bi$_2$Se$_3$\ films and derived scales.} $\Delta_0=\Delta/2$, $\Delta_1=B$, $v_{\mathrm F}$, $D$ and $\tilde V$ from ref.~\cite{zhang2010}; crossover energy $\hbar\omega^*=v_{\mathrm F}^2/\Delta_1$; $\Lambda=\omega^*/\omega$, Klein ratio $\kappa=|D|/(\Delta_1+v_{\mathrm F}^2/\hbar\omega)$ and leading-order threshold field $E_c$ for circularly polarized light, all at $\hbar\omega=0.80$\,eV ($\lambda=1550$\,nm). Light-written channels require $\kappa<1$.}
\label{tab:par}
\small\sffamily
\begin{tabular}{lcccccccccc}
\toprule
QL & $\Delta_0$ (meV) & $\Delta_1$ (eV\,\AA$^2$) & $v_{\mathrm F}$ (eV\,\AA) & $D$ (eV\,\AA$^2$) & $\tilde V$ (meV) & $\hbar\omega^*$ (eV) & $\Lambda$ & $\kappa$ & $E_c$ (V\,m$^{-1}$)\\
\midrule
2 & 126 & 21.8 & 3.10 & $-14.4$ & 0 & 0.44 & 0.55 & 0.43 & $4.9\times10^8$\\
3 & 69 & 18.0 & 3.17 & $-9.7$ & 38 & 0.56 & 0.70 & 0.32 & $3.8\times10^8$\\
4 & 35 & 10.0 & 2.95 & $-8.0$ & 53 & 0.87 & 1.09 & 0.38 & $3.3\times10^8$\\
5 & 20.5 & 5.0 & 2.98 & $-15.3$ & 57 & 1.78 & 2.22 & 0.95 & $2.9\times10^8$\\
\bottomrule
\end{tabular}
\end{table*}

\subsection*{Effective Hamiltonian}
Writing $H(t)=\sum_nH_n\mathrm{e}^{\mathrm{i} n\omega t}$, the leading high-frequency term is $H^{\mathrm{eff}}=H_0+\sum_{n>0}[H_n,H_{-n}]/n\hbar\omega$ (refs.~\cite{eckardt2015,bukov2015}). For the partner $h_s$ with $\mathbf{A}=\tfrac12(\bm{\mathcal{A}}\mathrm{e}^{-\mathrm{i}\omega t}+\mathrm{c.c.})$, the $\mathbf{A}^2$ terms give $H_0\ni-(s\Delta_1\sigma_z+D)\langle|\mathbf{A}|^2\rangle_t=-(s\Delta_1\sigma_z+D)I$. The commutator of the Dirac terms gives $-(v_{\mathrm F}^2/\hbar\omega)\,\mathrm{Im}(\mathcal{A}_x^*\mathcal{A}_y)\,\sigma_z=-(v_{\mathrm F}^2/\hbar\omega)S\sigma_z$, and the cross commutator with the $\Delta_1\{\mathbf{k},\bm{\mathcal{A}}\}$ terms renormalizes the velocity. The second harmonics, $H_{\pm2}\propto(s\Delta_1\sigma_z+D)$, commute with each other. This yields equation~\eqref{eq:heff} for arbitrary elliptical polarization, which we verified symbolically. Field gradients add terms of relative order $\Delta_1/\hbar v_{\mathrm F} w$ and $|D|/\hbar v_{\mathrm F} w$. At this order, the term that involves the phase of $\bm{\mathcal{A}}$ is $(2(\Delta_1^2+D^2)/\hbar\omega)\,\bm{\mathcal{W}}\cdot\mathbf{k}$, plus a $\sigma_z$ term of the same order, with the optical current $\bm{\mathcal{W}}=\mathrm{Im}[(\bm{\mathcal{A}}^*\!\cdot\nabla)\bm{\mathcal{A}}]$; for a circularly polarized $\mathrm{LG}_\ell$ beam $\bm{\mathcal{W}}=(\partial_rI/2+\ell I/r)\hat{\bm\varphi}$, which couples to the electronic angular momentum $L_z=r\hat{\bm\varphi}\cdot\mathbf{k}$ with an energy below $10^{-3}$\,meV here (Supplementary Note~1).

\subsection*{Exact $\Gamma$-point quasienergies}
At $\mathbf{k}=0$ and for circular polarization, the driven partner is a two-level system in a field rotating at $\omega$. The transformation $U(t)=\mathrm{e}^{-\mathrm{i}\sigma\omega t\sigma_z/2}$ makes it static, $H_{\mathrm{rot}}=(sM-\sigma\hbar\omega/2)\sigma_z+v_{\mathrm F} A\sigma_y$ with $M=\Delta_0-\Delta_1A^2$ and $A^2=I$. Because $U(T)=-1$, the quasienergies are $\hbar\omega/2\pm[(sM-\sigma\hbar\omega/2)^2+v_{\mathrm F}^2A^2]^{1/2}$ modulo $\hbar\omega$. The Floquet mass of the partner with $s=\sigma$ is $\hbar\omega/2-[(M-\hbar\omega/2)^2+v_{\mathrm F}^2A^2]^{1/2}$, whose zero, $M(\hbar\omega-M)=v_{\mathrm F}^2A^2$, differs from the leading-order threshold by $\mathcal{O}(\Delta_0/\hbar\omega)$ (1.2\% in intensity for 4\,QL at 0.80\,eV). Full Floquet-matrix diagonalizations with 21 harmonics agree and also cover linear polarization (Fig.~\ref{fig:concept}e).

\subsection*{Four-band Chern numbers}
To exclude any reliance on the block decomposition, we regularize equation~\eqref{eq:H} on a square lattice ($k\to\sin ka/a$, $k^2\to2(2-\cos k_xa-\cos k_ya)/a^2$, $a=4$\,\AA), build the four-band effective Hamiltonian numerically from the time-Fourier components of the Peierls-substituted Hamiltonian, and evaluate the non-Abelian Fukui--Hatsugai--Suzuki Chern number\cite{fukui2005} of its two lowest bands on a $36\times36$ grid. The inverted partner changes its Chern number by one at the threshold, whereas under linear polarization both partners invert simultaneously and $C$ stays zero (Supplementary Table~1). The same construction with $\tilde V\tau_z$ confirms the substrate-asymmetry onset.

\subsection*{Exact radial spectra}
For rotationally symmetric Stokes fields, $j=m+\tfrac12$ is conserved. With $\psi=(f(r)\mathrm{e}^{\mathrm{i} m\varphi},g(r)\mathrm{e}^{\mathrm{i}(m+1)\varphi})$, each partner of equation~\eqref{eq:heff} reduces to a radial problem (Supplementary Note~4), which we discretize with a finite-volume, staggered and fermion-doubling-free grid in the $r\,\mathrm{d} r$ measure ($\Delta r=2.5$\,nm, $r\le7\,\upmu$m), including the spatially varying velocity, the ponderomotive potential and the $-Dk^2$ term. The symmetrized matrix is real, symmetric and pentadiagonal; we compute all eigenvalues in an energy window and the eigenvectors by inverse iteration, for $-160\le m<160$. The scheme reproduces Bessel-function spectra to $2\times10^{-5}$, the analytic Jackiw--Rebbi\cite{jackiw1976} dispersion of a smooth circular wall, $E=\mp\hbar v(m+\tfrac12)/r_0$, to $0.2\%$, and halving $\Delta r$ changes the chiral levels by less than $2\times10^{-4}$\,meV.

\subsection*{Lattice calculations}
For non-symmetric beams and $\tilde V=0$ (so that the partners decouple), we use $h_s=t(\sin k_y\sigma_x-\sin k_x\sigma_y)+s[M_s(\mathbf{r})-2B(2-\cos k_x-\cos k_y)]\sigma_z$ (related to equation~\eqref{eq:heff} by the unitary $\sigma_z$) on $64\times64$ sites with open boundaries, $t=1$, $B=0.6$ and $M_s(\mathbf{r})=M_0[1-u(\mathbf{r})(1+s\sigma(\mathbf{r})\Lambda)]$, $M_0=1.5$ ($\xi=ta/M_0=0.67a$); beam parameters are listed in Supplementary Table~3. Each partner is diagonalized exactly. The topology is mapped with Kitaev's local index\cite{kitaev2006}, $C(\mathbf{r}_0)=-12\pi\mathrm{i}\sum_{j\in\mathcal{R}_1,k\in\mathcal{R}_2,l\in\mathcal{R}_3}(P_{jk}P_{kl}P_{lj}-P_{jl}P_{lk}P_{kj})$, where $P$ is the projector on the occupied states and $\mathcal{R}_{1,2,3}$ are the three counter-clockwise $120^\circ$ sectors of a disk of radius $5a$ centred at the plaquette centre $\mathbf{r}_0$; the overall sign follows the convention above, and $C$ is summed over both partners. Unlike the Bianco--Resta marker\cite{bianco2011}, which we also computed (Supplementary Fig.~2), it carries no line charges at smooth curved walls. A slowly varying scalar potential shifts the local band centres but does not change the topology of the locally lower band, and the velocity texture is topologically irrelevant; both are omitted here and treated exactly in the radial spectra. Bond (particle) currents are $J_{\mathbf{r}\to\mathbf{r}'}=-2\,\mathrm{Im}\,\psi_{\mathbf{r}}^\dagger T_{\mathbf{r}\mathbf{r}'}\psi_{\mathbf{r}'}$ with $T_{\mathbf{r}\mathbf{r}'}=\langle\mathbf{r}|h_s|\mathbf{r}'\rangle$, summed over in-gap states; for uniform flakes with $C=\pm1$ they circulate clockwise and counter-clockwise, respectively, consistent with the chirality of the radial spectra. Disorder is modelled by an on-site potential uniformly distributed in $[-W/2,W/2]$, identical for both partners, which preserves time reversal.

\subsection*{Exact Floquet calculations}
We solve the Floquet problem in Sambe space, $(H_F)_{nn'}=H_{n-n'}+n\hbar\omega\,\delta_{nn'}$, with photon numbers $|n|\le N$, for the partners $h_s(\mathbf{k}+\mathbf{A}(\mathbf{r},t))$ including $-D(\mathbf{k}+\mathbf{A})^2$ and the symmetrized products $\{\mathbf{k},\mathbf{A}\}$. For uniform drives (Fig.~\ref{fig:floquet}a) $N=8$. For walls (Fig.~\ref{fig:floquet}b--d) the drive varies along $x$ on a periodic box of length $L$ and is uniform along $y$ up to an optional phase gradient, $\bm{\mathcal{A}}(x)\mathrm{e}^{\mathrm{i} qy}$; with $q\neq0$ the quantity $K=k_y+qn$ is conserved. We use plane waves $k_j=2\pi j/L$ with $|k_j|\le k_{\mathrm{cut}}$ and smooth periodic profiles whose Fourier series terminate or converge super-exponentially, so that all matrix elements are exact: a $\sigma^+$ line focus $A(x)=1.6A_c\cos^8(\pi x/L)$ with $L=4\,\upmu$m (walls at $|x|=0.43\,\upmu$m), and a helicity texture of uniform intensity, $a_+=A\cos\theta$, $a_-=A\sin\theta$ with $\theta(x)=\tfrac{\pi}{4}[1+\cos(2\pi x/L)]$ and $L=8\,\upmu$m, whose L-lines lie at $x=\pm L/4$. The cutoff $k_{\mathrm{cut}}=0.04$--$0.06\,\text{\AA}^{-1}$ excludes the resonant region, from which the channels are decoupled by momentum mismatch. Spectra change by less than $10^{-6}$\,meV between $N=2$ and $N=4$ and between $k_{\mathrm{cut}}=0.04$ and $0.06\,\text{\AA}^{-1}$ (Supplementary Fig.~4).

\subsection*{Klein criterion}
Near a wall with normal $\hat{\mathbf{x}}$ we linearize $M_s=M'x$ and $V=V_w+V'x$. A unitary rotation of the Pauli matrices maps the wall Hamiltonian at fixed $k_y$, $\tilde v(k_x\sigma_y-k_y\sigma_x)+M'x\sigma_z+V'x$, onto a Dirac fermion with mass $-\tilde vk_y$ in crossed magnetic ($eB\leftrightarrow M'/\tilde v$) and electric ($eE\leftrightarrow V'$) fields. A Lorentz boost with velocity $\beta\tilde v$, $\beta=V'/M'$, removes the electric field when $|\beta|<1$ (ref.~\cite{lukose2007}): the non-chiral levels then scale as $(1-\beta^2)^{3/4}$, and the zeroth level, whose energy equals the mass, disperses with velocity $\tilde v(1-\beta^2)^{1/2}$---the chiral branch. For $|\beta|>1$ all states are scattering states. We confirmed the velocity reduction with a one-dimensional diagonalization of the linearized wall and, at the real scale, with the radial spectra. Along a wall written by circularly polarized light, $M'=-(\Delta_1+v_{\mathrm F}^2/\hbar\omega)\partial_xI$ and $V'=-D\partial_xI$, so $\beta=\kappa$ of equation~\eqref{eq:klein}. Note that $\kappa>1$ requires $|D|>\Delta_1$; for 5\,QL this holds already without light, so that the $k\cdot p$ model is also gapless at large $k$ (Supplementary Note~7).

\subsection*{Substrate asymmetry}
Adding $\tilde V\tau_z$ to equation~\eqref{eq:H}, the $\Gamma$-point eigenvalues of the film driven by circularly polarized light are $\pm g\pm[M^2+\tilde V^2]^{1/2}$ with $g=(v_{\mathrm F}^2/\hbar\omega)I$ and $M=\Delta_0-\Delta_1I$, so the QAH onset is $g=[M^2+\tilde V^2]^{1/2}$. Four-band Chern numbers confirm it ($C$ changes between 0.95 and 1.05 times the predicted onset for 4\,QL with $\tilde V=53$\,meV), and the exact $\Gamma$-point solution in the rotating frame gives onset intensities within 8\% of this value (Supplementary Table~2).

\subsection*{Fields and intensities}
For circular polarization $\langle|\mathbf{E}|^2\rangle=\omega^2I$ (in units $e=\hbar=1$), so $E_c=\omega\sqrt{I_c}$ is the magnitude of the rotating in-plane field at threshold and $c\varepsilon_0E_c^2$ the corresponding vacuum intensity. For a film much thinner than the wavelength on a substrate of index $n_s$, the in-plane field at the film is $2/(1+n_s+Z_0\sigma_s)$ times the incident field, where $Z_0$ is the vacuum impedance and $\sigma_s$ the sheet conductance of the film ($Z_0\sigma_s\approx0.01$ for the two surface Dirac cones, $\sigma_s=e^2/8\hbar$). The longitudinal field of the focused beam couples to $\tau_z$ and rescales $\Delta_0$ and $\Delta_1$ by $J_0(eE_zd/\hbar\omega)$, where $d$ is the film thickness; even without dielectric screening this only displaces the walls slightly (Supplementary Note~10).

\section*{Data availability}
All data generated in this study are provided in the Source Data file and in the Supplementary Information.

\section*{Acknowledgements}
This work was supported by the Research Foundation--Flanders (FWO-Vlaanderen), the FWO-FNRS EOS project ShapeME, and the Special Research Funds (BOF) of the University of Antwerp.

\section*{Author contributions}
\textbf{Mohammad Shafiei}: Conceptualization, methodology, programming, writing -- original draft and editing. \textbf{Milorad V.\ Milo\v{s}evi\'c}: Supervision, conceptualization, writing -- review \& editing.

\section*{Competing interests}
The authors declare no competing interests.

\end{document}


\onehalfspacing
\begin{center}
{\sffamily\bfseries\Large Supplementary Information\par}
\vspace{6pt}
{\sffamily\bfseries\large Structured light writes real-space Chern textures in topological insulator films\par}
\vspace{8pt}
{\sffamily Mohammad Shafiei and Milorad V. Milo\v{s}evi\'c\par}
\vspace{2pt}
{\sffamily\small COMMIT, Department of Physics \& NANOlight Center of Excellence, University of Antwerp, Belgium\par}
\end{center}

\tableofcontents
\vspace{6pt}

\section*{Supplementary Note 1: Effective Hamiltonian for an arbitrary local polarization}
\addcontentsline{toc}{section}{Supplementary Note 1: Effective Hamiltonian for an arbitrary local polarization}

\paragraph{Harmonics.} We write the drive as $\mathbf{A}(\mathbf{r},t)=\tfrac12[\bA(\mathbf{r})\ee^{-\ii\omega t}+\bA^*(\mathbf{r})\ee^{\ii\omega t}]$ and expand the partner $h_s(\mathbf{k}+\mathbf{A})$, with $h_s(\mathbf{k})=\vF(k_x\sigma_y-k_y\sigma_x)+s(\Delta_0-\Delta_1k^2)\sigma_z-Dk^2$ and $\mathbf{k}=-\ii\nabla$, in harmonics $H(t)=\sum_nH_n\ee^{\ii n\omega t}$. With minimal coupling, $(\mathbf{k}+\mathbf{A})^2=k^2+\{\mathbf{k},\mathbf{A}\}+\mathbf{A}^2$, where $\{\mathbf{k},\mathbf{A}\}=\sum_j(k_jA_j+A_jk_j)$. Defining $\mathcal{T}\equiv s\Delta_1\sigma_z+D$,
\begin{align}
H_0&=h_s(\mathbf{k})-\mathcal{T}\,I,\qquad I=\tfrac12|\bA|^2,\label{eq:H0}\\
H_{-1}&=\tfrac{\vF}{2}(\cA_x\sigma_y-\cA_y\sigma_x)-\tfrac12\mathcal{T}\{\mathbf{k},\bA\},\qquad H_{+1}=H_{-1}^\dagger,\label{eq:H1}\\
H_{-2}&=-\tfrac14\mathcal{T}\,(\bA\cdot\bA),\qquad H_{+2}=H_{-2}^\dagger.\label{eq:H2}
\end{align}
For $\bA=\sqrt2(a_+\hat{\mathbf{e}}_++a_-\hat{\mathbf{e}}_-)$ one has $\cA_x=a_++a_-$, $\cA_y=\ii(a_+-a_-)$, so that $\tfrac12|\bA|^2=|a_+|^2+|a_-|^2=I$, $\mathrm{Im}(\cA_x^*\cA_y)=|a_+|^2-|a_-|^2=S$ and $\tfrac14\bA\cdot\bA=a_+a_-$.

\paragraph{Leading order.} The leading high-frequency (van Vleck) Hamiltonian is $H^{\mathrm{eff}}=H_0+\sum_{n>0}[H_n,H_{-n}]/n\hw$ (refs.~\cite{eckardt2015,bukov2015}); with our convention $(H_F)_{nn'}=H_{n-n'}+n\hw\,\delta_{nn'}$ for the Floquet (Sambe) matrix it follows from second-order degenerate perturbation theory in the photon number. For a uniform field, (i) the Dirac terms give $[H_1,H_{-1}]\ni-\vF^2\,\mathrm{Im}(\cA_x^*\cA_y)\sigma_z=-\vF^2S\sigma_z$; (ii) the cross commutators between the Dirac terms and $\mathcal{T}\{\mathbf{k},\bA\}=2\mathcal{T}\,\mathbf{k}\cdot\bA$ give $2\vF s\Delta_1\sum_{a,j}\sigma_ak_j\,\mathrm{Im}(\cA_a^*\cA_j)=-2s\Delta_1\vF S\,(k_x\sigma_y-k_y\sigma_x)$; (iii) $[H_2,H_{-2}]=0$, because both are proportional to the same matrix $\mathcal{T}$. Hence
\begin{equation}
H^{\mathrm{eff}}=\vF\Big(1-\frac{2s\Delta_1S}{\hw}\Big)(k_x\sigma_y-k_y\sigma_x)+s\Big(\Delta_0-\Delta_1I-s\frac{\vF^2}{\hw}S-\Delta_1k^2\Big)\sigma_z-D(k^2+I),
\label{eq:heffS}
\end{equation}
which is equation~(3) of the main text. We verified equation~\eqref{eq:heffS} symbolically for arbitrary complex $(\cA_x,\cA_y)$. The overall sign of the Dirac term [$k_x\sigma_y-k_y\sigma_x$ versus $k_y\sigma_x-k_x\sigma_y$, related by the unitary $\sigma_z$] affects neither the masses nor the velocity factor, nor the Chern numbers.

\paragraph{Gradient corrections.} For a spatially varying $\bA(\mathbf{r})$, $\mathbf{k}$ and $\bA$ no longer commute. Writing $H_{\pm1}=P_\pm+Q_\pm$ with $P_-=\tfrac{\vF}{2}(\cA_x\sigma_y-\cA_y\sigma_x)$ and $Q_-=-\tfrac12\mathcal{T}\{\mathbf{k},\bA\}$, the commutator $[P_+,P_-]$ of multiplication operators is unchanged. The cross terms $[P_+,Q_-]+[Q_+,P_-]$ acquire (a) in-plane Zeeman-like terms $\propto\vF\Delta_1\,\mathrm{Im}[\cA_a(\nabla\cdot\bA^*)]\sigma_a$ ($a=x,y$) from $\{k_j,\cA_j\}=2\cA_jk_j-\ii\partial_j\cA_j$, and (b) terms $\propto\vF \mathcal{T}\,\mathcal{W}_j\sigma_a$ from the derivatives of $P_\pm$, where
\begin{equation}
\bm{\mathcal{W}}=\mathrm{Im}\big[(\bA^*\!\cdot\nabla)\bA\big].
\end{equation}
Both are of relative order $\Delta_1/\hbar\vF w$ or $|D|/\hbar\vF w$ compared with the Floquet mass $(\vF^2/\hw)S$; for $w=2\,\upmu$m, $\Delta_1/\hbar\vF w=1.7\times10^{-4}$. They shift the Dirac point by $\delta k\sim\Delta_1I/(\hw\,w)\sim10^{-6}\,\text{\AA}^{-1}$ and do not affect the local topology. Finally, with $F=\{\mathbf{k},\bA^*\}$ and $G=\{\mathbf{k},\bA\}$ one finds the operator identity $[F,G]=4\{\bm{\mathcal{W}},\mathbf{k}\}$ (the scalar terms cancel because $\nabla\cdot\bm{\mathcal{W}}=\mathrm{Im}[(\bA^*\!\cdot\nabla)(\nabla\cdot\bA)]$), so that
\begin{equation}
\frac{[Q_+,Q_-]}{\hw}=\frac{\mathcal{T}^2}{\hw}\{\bm{\mathcal{W}},\mathbf{k}\}=\frac{\Delta_1^2+D^2+2s\Delta_1D\sigma_z}{\hw}\{\bm{\mathcal{W}},\mathbf{k}\}.
\label{eq:W}
\end{equation}
At leading order this is the only term that depends on the phase of $\bA$. It couples the electron momentum to the optical current density $\bm{\mathcal{W}}$. For a circularly polarized vortex, $\bA=\sqrt2\,a(r)\ee^{\ii\ell\varphi}\hat{\mathbf{e}}_+$, one finds $\bm{\mathcal{W}}=(\tfrac12\partial_rI+\ell I/r)\hat{\bm\varphi}$ with $I=a^2$, so that equation~\eqref{eq:W} becomes $2(\Delta_1^2+D^2\pm2\Delta_1D)(\tfrac12\partial_rI+\ell I/r)L_z/(\hw\,r)$, a coupling to the electronic angular momentum $L_z$. For the wall states of Fig.~2 within 7\,meV of $E_w$ (4-QL films, $\hw=0.80$\,eV, $w=2\,\upmu$m), first-order perturbation theory with the exact radial eigenstates gives shifts that grow linearly with $m$ and remain below $5\times10^{-4}$\,meV (largest at the inner wall), more than two orders of magnitude below the smallest chiral level spacing (0.11\,meV at the outer wall). The $\partial_rI$ part, present even for $\ell=0$, is the contribution of the spin current. At the next order in $1/\hw$, a phase gradient $q$ of the drive also produces a Doppler-type correction: an electron moving with group velocity $v_g$ along the gradient sees the drive at frequency $\omega-qv_g$, which changes the Floquet mass by a relative amount $\sim qv_g/\omega\sim10^{-3}$. The exact Floquet calculations of Supplementary Note~6, which include all of these terms, give $\delta E\approx0.018\,\hbar qv_g$ for the chiral modes, that is at most 18\,$\upmu$eV for $q\le\omega/c$ (Fig.~5d of the main text).

\section*{Supplementary Note 2: Time reversal, helicity and four-band Chern numbers}
\addcontentsline{toc}{section}{Supplementary Note 2: Time reversal, helicity and four-band Chern numbers}
The film Hamiltonian is invariant under $\Theta=\ii\sigma_y\mathcal{K}$, which maps $\Pi=\sigma_z\tau_x\to-\Pi$ and hence $h_+\leftrightarrow h_-$. A drive with polarization $\sigma$ is mapped onto one with $-\sigma$ [$\mathbf{A}(t)\to-\mathbf{A}(-t)$]. Therefore $M_+(\sigma)=M_-(-\sigma)$ and $C(-\sigma)=-C(\sigma)$ for the whole film. For linear polarization $-\mathbf{A}(-t)=\mathbf{A}(t+T/2)$, so the Floquet Hamiltonian is time-reversal symmetric and $C=0$.

To exclude any reliance on the block decomposition, we regularized equation~(1) of the main text on a square lattice ($a=4$\,\AA), constructed the four-band effective Hamiltonian directly from the time-Fourier components of the Peierls-substituted Hamiltonian, $H^{\mathrm{eff}}=H_0+\sum_{n=1}^{3}[H_n,H_{-n}]/n\hw$, and evaluated the non-Abelian Fukui--Hatsugai--Suzuki Chern number\cite{fukui2005} of its two lowest bands on a $36\times36$ grid (Supplementary Table~\ref{tab:fourband}). The inverted partner changes its Chern number by one between $I/I_c=0.9$ and 1.1, and the minimal direct gap closes in between; under linear polarization both partners invert simultaneously and $C$ stays zero.

\begin{table}[H]
\centering
\caption{\textbf{Four-band Chern numbers.} Total Chern number (convention of Methods) of the two lowest bands of the four-band effective Hamiltonian of 4-QL \Bi\ at $\hw=0.80$\,eV versus $I/I_c$, where $I_c$ is the leading-order threshold of circularly polarized light. For linear polarization (LPL) the same $I$ is used. In parentheses: minimal direct gap over the Brillouin zone (meV).}
\label{tab:fourband}
\small\sffamily
\begin{tabular}{lccccc}
\toprule
$I/I_c$ & 0.5 & 0.9 & 1.1 & 1.5 & 2.5\\
\midrule
$\sigma^+$ & 0 (35.1) & 0 (7.2) & $-1$ (6.6) & $-1$ (34.3) & $-1$ (76.2)\\
$\sigma^-$ & 0 (35.1) & 0 (7.2) & $+1$ (6.6) & $+1$ (34.3) & $+1$ (76.2)\\
LPL & 0 (53.3) & 0 (39.9) & 0 (33.3) & 0 (20.0) & 0 (13.1)\\
\bottomrule
\end{tabular}
\end{table}

\section*{Supplementary Note 3: Exact quasienergies at $\Gamma$}
\addcontentsline{toc}{section}{Supplementary Note 3: Exact quasienergies at Gamma}
At $\mathbf{k}=0$ and for circular polarization, $\mathbf{A}(t)=A(\cos\omega t,\sigma\sin\omega t)$ and $h_s=\vF A(\cos\omega t\,\sigma_y-\sigma\sin\omega t\,\sigma_x)+s(\Delta_0-\Delta_1A^2)\sigma_z$ (the constant $-DA^2$ is dropped). The in-plane term rotates at frequency $\sigma\omega$ about $\sigma_z$. The transformation $U(t)=\ee^{-\ii\sigma\omega t\sigma_z/2}$ makes the Hamiltonian static, $H_{\mathrm{rot}}=(sM-\sigma\hw/2)\sigma_z+\vF A\sigma_y$ with $M=\Delta_0-\Delta_1A^2$. Since $U(T)=-1$, the Floquet quasienergies are $\hw/2\pm[(sM-\sigma\hw/2)^2+\vF^2A^2]^{1/2}$ modulo $\hw$. The gap of the partner with $s=\sigma$ closes at
\begin{equation}
M(\hw-M)=\vF^2A^2\quad\Longleftrightarrow\quad\Delta_0-\Delta_1A^2=\frac{\vF^2A^2}{\hw}+\mathcal{O}\Big(\frac{\vF^4A^4}{\hbar^3\omega^3}\Big),
\end{equation}
whereas the gap of the other partner never closes for $M>0$. For 4\,QL at 0.80\,eV the exact threshold intensity is 1.2\% below the leading-order value; for 5\,QL at 1.5\,eV it is 0.4\% below. At $\hw=0.16$--0.19\,eV, the photon energies of mid-infrared Floquet experiments\cite{mahmood2016,mciver2020}, the exact threshold of 4-QL films is 13--17\% below the leading-order value and corresponds to in-plane fields of 3.4--4.4$\times10^7$\,V\,m$^{-1}$. Floquet-matrix diagonalizations with 21 harmonics reproduce the rotating-frame result and also cover linear polarization (Fig.~1e of the main text).

\section*{Supplementary Note 4: Exact angular-momentum-resolved spectra}
\addcontentsline{toc}{section}{Supplementary Note 4: Exact angular-momentum-resolved spectra}
For rotationally symmetric Stokes fields, $J_z=L_z+\sigma_z/2$ is conserved. With $\psi=(f(r)\ee^{\ii m\varphi},g(r)\ee^{\ii(m+1)\varphi})$ and $h_s=v(r)(k_y\sigma_x-k_x\sigma_y)+s[M(r)-\Delta_1k^2]\sigma_z+V(r)-Dk^2$ (the form used in the code, unitarily equivalent to equation~(3) of the main text),
\begin{align}
Ef&=[sM+V]f+(s\Delta_1+D)\nabla_m^2f+\mathcal{B}g,&\mathcal{B}&=v\Big(\partial_r+\frac{m+1}{r}\Big)+\frac{v'}{2},\\
Eg&=[-sM+V]g+(-s\Delta_1+D)\nabla_{m+1}^2g+\mathcal{B}^\dagger f,&\mathcal{B}^\dagger&=-v\Big(\partial_r-\frac{m}{r}\Big)-\frac{v'}{2},
\end{align}
with $\nabla_n^2=r^{-1}\partial_rr\partial_r-n^2/r^2$. We discretize on a staggered grid: the component with the smaller $|$angular index$|$ lives on half-integer points $r=(j+\tfrac12)\Delta r$ (finite-volume Laplacian with zero flux at $r=0$), the other on integer points $r=(j+1)\Delta r$ with a Dirichlet condition at $r=0$. The first-derivative operator couples the two sub-grids and is therefore free of fermion doubling. The resulting matrix is self-adjoint in the $r\,\dd r$ measure; after symmetrization it is real, symmetric and pentadiagonal, and we diagonalize it in an energy window with LAPACK band solvers, computing eigenvectors by inverse iteration. 

\section*{Supplementary Note 5: Lattice calculations and local topological markers}
\addcontentsline{toc}{section}{Supplementary Note 5: Lattice calculations and local topological markers}
The lattice model, Kitaev's three-region index\cite{kitaev2006} and the Bianco--Resta marker\cite{bianco2011} are defined in Methods; the sign of both markers was fixed by uniform flakes with known Chern number ($C=\pm1$ for $s=\pm1$ and $M>0$). Supplementary Fig.~\ref{fig:S2} compares the two markers along a line through the centre of the petal beam and of the full-Poincar\'e beam. Kitaev's index, which averages over a disk of radius $5a$, interpolates monotonically across each wall over a few lattice constants and is quantized away from the walls. For the petal, full-Poincar\'e and pinwheel textures, both partner indices deviate from their predicted values by less than 0.003 at plaquettes farther than $4a$ from the predicted walls wherever such plaquettes exist (Supplementary Table~\ref{tab:quant}); the narrow $C=+1$ ring of the full-Poincar\'e texture has no plaquettes meeting this distance criterion. The Bianco--Resta marker reaches the same values deep inside wide domains, but at smooth curved walls it develops large excursions: it reaches $+1.09$ in the petal texture, whose predicted values are 0 and $-1$, and ranges from $-1.97$ to $+2.05$ in the full-Poincar\'e texture. These are not simple interface dipoles: they carry a net weight per unit wall length that is compensated at the outer edge of the flake (the marker summed over the whole flake vanishes to $10^{-10}$). Because such excursions can be mistaken for additional domains, the maps of Fig.~3 of the main text use Kitaev's index.

Supplementary Fig.~\ref{fig:S3} shows the Kitaev index of the full-Poincar\'e texture in the presence of time-reversal-symmetric on-site disorder (one realization each). Disorder of width $W=t$ and $2t$, comparable to the local bulk gaps of the written domains (the smallest bulk gap of the lattice model, over both partners and the Brillouin zone, is $1.3t$ at the centre of the $C=+1$ ring and $1.6t$ in the core), leaves the domain pattern unchanged: farther than $4a$ from the predicted walls the index stays within 0.001 of its quantized value, and along the centre of the narrow $C=+1$ ring it decreases only from 0.99 to 0.98 (Supplementary Table~\ref{tab:quant}).

The beam parameters of the lattice calculations are listed in Supplementary Table~\ref{tab:params}.

\section*{Supplementary Note 6: Exact Floquet calculations}
\addcontentsline{toc}{section}{Supplementary Note 6: Exact Floquet calculations}
\paragraph{Sambe space.} We solve $(H_F)_{nn'}=H_{n-n'}+n\hw\,\delta_{nn'}$, $|n|\le N$, with the exact harmonics of equations~\eqref{eq:H0}--\eqref{eq:H2}; no high-frequency expansion and no local approximation is made. For a drive that varies along $x$ on a periodic box of length $L$ and carries a phase gradient along $y$, $\bA(x)\ee^{\ii qy}$, the harmonic $H_{\mp1}$ changes $k_y$ by $\pm q$, so the quantity $K=k_y+qn$ is conserved and each photon sector $n$ carries $k_y=K-qn$. Matrix elements of the drive between plane waves $k_j=2\pi j/L$ are the Fourier coefficients of $\cA_x(x)$, $\cA_y(x)$, $I(x)$ and $a_+a_-(x)$; we choose smooth profiles whose Fourier series terminate (line focus) or converge super-exponentially (helicity texture, via the Jacobi--Anger expansion), so that these matrix elements are exact to machine precision. The symmetrized products are $\langle j|\{k_x,f\}|j'\rangle=(k_j+k_{j'})f_{j-j'}$ and $\{k_y,f\ee^{\pm\ii qy}\}\to(k_y^{\mathrm{out}}+k_y^{\mathrm{in}})f$.

\paragraph{Resonances and momentum mismatch.} Under a uniform drive the exact quasienergy bands follow equation~(3) near $\Gamma$ (Fig.~5a). The one-photon resonance between the dressed bands occurs at $|\mathbf{k}|\approx0.13\,\text{\AA}^{-1}$, and because $D\neq0$ makes the bands asymmetric, a folded replica of the conduction band reaches the wall energy at $|\mathbf{k}|\approx0.15$--$0.16\,\text{\AA}^{-1}$; the two-photon resonance lies at $|\mathbf{k}|\approx0.22\,\text{\AA}^{-1}$. The written channels are composed of momenta $|\mathbf{k}|\lesssim10^{-2}\,\text{\AA}^{-1}$. A beam couples momenta that differ by $\Delta k$ through the Fourier components of its profile; for a Gaussian beam of waist $w$ these scale as $\exp(-\Delta k^2w^2/4)$, which for $\Delta k=0.14\,\text{\AA}^{-1}$ and $w=2\,\upmu$m is $\exp(-2\times10^6)$. Within the $k\cdot p$ model the channels are therefore decoupled from the resonant states; in real films the resonant region also lies outside the range of validity of the $k\cdot p$ description. In the calculations of Fig.~5b--d we use such band-limited profiles and a cutoff $k_{\mathrm{cut}}=0.04$--$0.06\,\text{\AA}^{-1}$, which excludes the resonant region while keeping all momenta of the channels.

\paragraph{Convergence.} For the line focus of Fig.~5b, the quasienergies near $E_w$ change by less than $10^{-6}$\,meV when the number of harmonics is increased from $N=2$ to $N=3$ and 4, and when the plane-wave cutoff is varied between $k_{\mathrm{cut}}=0.04$ and $0.06\,\text{\AA}^{-1}$ (Supplementary Fig.~\ref{fig:S4}). The chiral states carry 97.5--97.9\% of their weight in the zero-photon sector, the remainder mainly in the one-photon sectors. Eigenpairs near the wall energy are obtained by shift-invert Lanczos iteration with a sparse LU factorization of $H_F-E_w$; the Sambe matrices have dimension $2(2N+1)N_k$ with $N_k=637$ (line focus) and $1019$ (helicity texture) plane waves.

\paragraph{Helicity texture.} For the uniform-intensity texture of Fig.~5c, $\sigma(x)=-\sin[\tfrac{\pi}{2}\cos(2\pi x/L)]$ changes sign at $x=\pm L/4$; with $u=0.85$ the partner $h_+$ is inverted where $\sigma>\sigma_1$ and $h_-$ where $\sigma<-\sigma_1$, with $\sigma_1=(1/u-1)/\Lambda=0.16$, so that each L-line is flanked by a $h_+$ wall and a $h_-$ wall about 0.26\,$\upmu$m apart, enclosing a QSH strip. The intensity is uniform, so the ponderomotive potential is a constant $V=-DI$ and the Klein ratio vanishes for these walls. Because the two L-lines have opposite orientation, their channel pairs counter-propagate, which also lifts the degeneracy between the two L-lines at $k_y\neq0$. The mirror reflection about an L-line maps the drive onto itself (up to a time shift by $T/2$), because it reverses both the helicity texture and the photon helicity, and it exchanges the two partners; the two co-propagating channels of an L-line are therefore exactly degenerate. Their exact velocity, 2.69\,eV\,\AA, is 8\% below the leading-order value, 2.91\,eV\,\AA. This is again a next-order effect: at the nearly linear polarization of the walls ($\sigma=\pm0.16$) the exact Floquet bands of the uniformly driven film acquire an anisotropic velocity, 2.69\,eV\,\AA\ perpendicular and 2.91\,eV\,\AA\ parallel to the major axis of the polarization ellipse (the $x$ axis), and the channels, which propagate along $y$, inherit the former to within 0.2\%. For the line focus of Fig.~5b, the exact Floquet velocity of the uniformly driven film at the wall intensity, 2.76\,eV\,\AA\ (leading order, 2.83\,eV\,\AA), gives $\tilde v(1-\kappa^2)^{1/2}=2.55$\,eV\,\AA, within 0.4\% of the exact chiral velocity.

\paragraph{Phase gradient.} Imposing $\ee^{\ii qy}$ on the drive of Fig.~5b shifts the chiral quasienergies by $\delta E=\alpha\hbar qv_g$ with $\alpha=0.017$--$0.018$ for both $q=4\times10^{-4}$ and $4\times10^{-3}\,\text{\AA}^{-1}$ and for both walls (Fig.~5d). The shift is linear in $q$ and odd in the group velocity, as expected for the Doppler correction discussed in Supplementary Note~1. It cannot be absorbed into a relabelling of the momentum: the zero-photon component carries $k_y=K$ exactly, and the mean photon number of the chiral states, $\langle n\rangle\approx+0.009$, would shift the mean momentum by $-q\langle n\rangle$, opposite in sign to the observed shift.

\section*{Supplementary Note 7: Ponderomotive potential and the Klein criterion}
\addcontentsline{toc}{section}{Supplementary Note 7: Ponderomotive potential and the Klein criterion}
Near a wall with normal $\hat{\mathbf{x}}$ we linearize $M_s=M'x$ and $V=V_w+V'x$. At fixed $k_y$ the wall problem, $H=\tilde vk_x\sigma_y-\tilde vk_y\sigma_x+M'x\sigma_z+V'x$, becomes, after the cyclic relabelling $(\sigma_y,\sigma_z,\sigma_x)\to(\sigma_x,\sigma_y,\sigma_z)$ (a rotation of the Pauli matrices), $\tilde vk_x\sigma_x+M'x\sigma_y-\tilde vk_y\sigma_z+V'x$: a two-dimensional Dirac fermion with mass $-\tilde vk_y$ in the Landau gauge of a magnetic field $eB\leftrightarrow M'/\tilde v$ (at zero guiding-centre momentum), in a crossed electric field $eE\leftrightarrow V'$. A Lorentz boost with velocity $\beta\tilde v$, $\beta=V'/M'$, removes the electric field when $|\beta|<1$ (ref.~\cite{lukose2007}). The non-chiral (Landau-like) levels then scale as $(1-\beta^2)^{3/4}$, and the zeroth level, whose energy equals the mass, disperses with velocity $\tilde v(1-\beta^2)^{1/2}$: this is the chiral branch. For $|\beta|>1$ all states are scattering states. A one-dimensional diagonalization of the linearized wall reproduces the velocity factor to $10^{-4}$ for $\beta=0.38$ and 0.6. Along a wall written by circularly polarized light, $M'=-(\Delta_1+\vF^2/\hw)\partial_xI$ and $V'=-D\partial_xI$, so $\beta=\kappa=|D|/(\Delta_1+\vF^2/\hw)$, independent of the beam profile. For walls where $\sigma$ also varies (vector beams) the helicity gradient enters $M_s'=-\Delta_1\partial_xI-s(\vF^2/\hw)\partial_xS$ and can increase or decrease $\beta$, which must then be evaluated wall by wall. For the full-Poincar\'e beam of Fig.~4a, $\beta=0.58$ ($h_+$, 0.63\,$\upmu$m), 0.20 ($h_-$, 0.84\,$\upmu$m) and 0.48 ($h_-$, 2.11\,$\upmu$m), different from $\kappa=0.38$ but all below one; the exact angular velocities ($+0.39$, $+0.34$ and $-0.12$\,meV) agree with $\tilde v(1-\beta^2)^{1/2}/r$ ($+0.38$, $+0.34$ and $-0.12$\,meV, with the sign set by the orientation of each wall).

\begin{figure}[H]
\centering
\includegraphics[width=\textwidth]{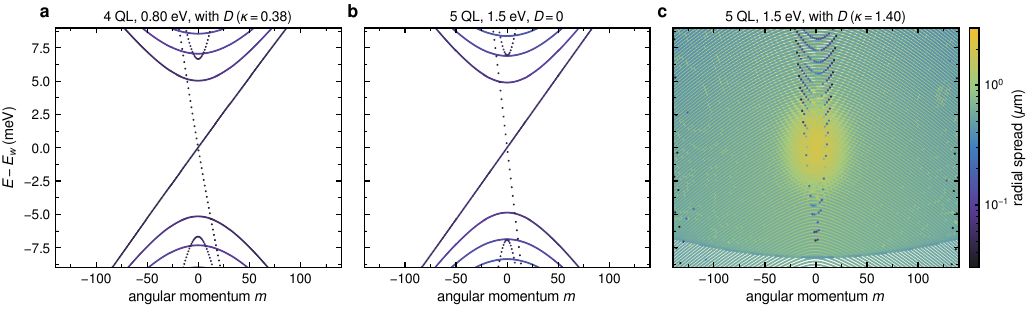}
\caption{\textbf{Klein criterion.} Exact spectra of the inverted partner for a $\sigma^+\mathrm{LG}_1$ annulus, coloured by the radial spread $(\langle r^2\rangle-\langle r\rangle^2)^{1/2}$ of each eigenstate. \textbf{a},~4\,QL, $\hw=0.80$\,eV, $A=1.6A_c$, with particle--hole asymmetry ($\kappa=0.38$). \textbf{b},~5\,QL, $\hw=1.5$\,eV, $A=2A_c$, without $D$. \textbf{c},~Same as \textbf{b} with $D=-15.3$\,eV\,\AA$^2$ ($\kappa=1.40$): no chiral ring branch survives, and the states near the wall energy spread over the beam ($\approx1\,\upmu$m). The localized levels near $m=0$ belong to the dark beam core, which acts as a quantum dot in the ponderomotive potential; above the curved edge near $E-E_w\approx-8$\,meV the continuum also extends outside the beam, into the conduction band of the undriven film. $E_w=-DI_c$ is the energy of the wall. Grid-scale states bound to the origin, which arise because the 5-QL $k\cdot p$ model with $|D|>\Delta_1$ is gapless at large $k$, are omitted.}
\label{fig:S1}
\end{figure}

\begin{figure}[H]
\centering
\includegraphics[width=\textwidth]{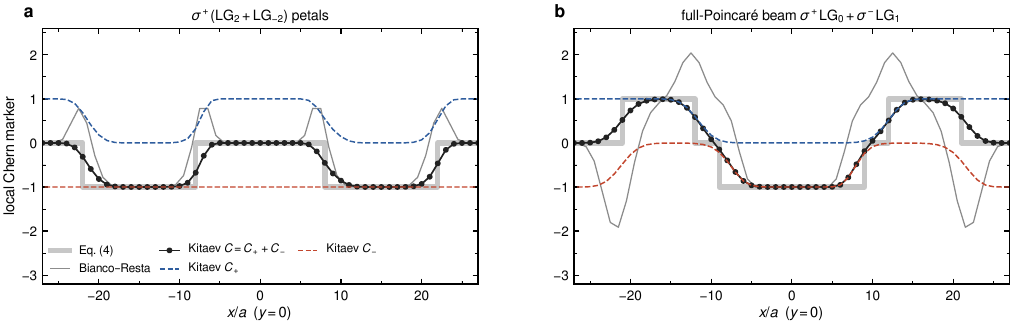}
\caption{\textbf{Local topological markers.} Markers along $y=0$ (Kitaev index on the plaquette row $y=0$; site-based quantities averaged over the rows $y=\pm a/2$) for the lattice realizations of \textbf{a},~the petal beam $\sigma^+(\mathrm{LG}_2+\mathrm{LG}_{-2})$ and \textbf{b},~the full-Poincar\'e beam of Fig.~3, compared with equation~(4) of the main text (thick grey). Black, Kitaev's index $C=C_++C_-$; dashed, its partner-resolved components; thin grey, Bianco--Resta marker of the same eigenstates.}
\label{fig:S2}
\end{figure}

\begin{figure}[H]
\centering
\includegraphics[width=\textwidth]{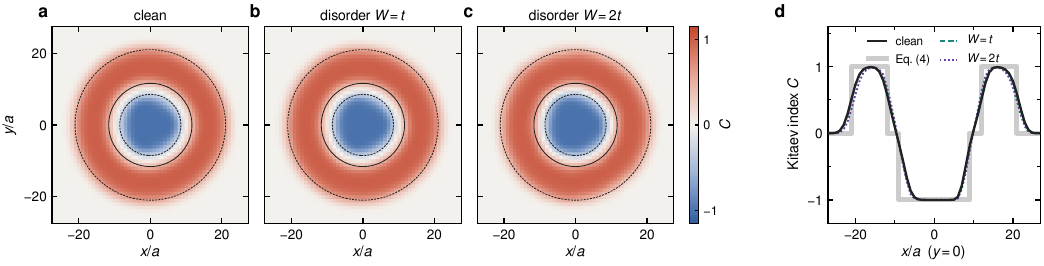}
\caption{\textbf{Robustness to disorder.} Kitaev's local Chern index of the full-Poincar\'e texture of Fig.~3b of the main text \textbf{a},~without disorder and \textbf{b},\textbf{c},~with time-reversal-symmetric on-site disorder, uniformly distributed in $[-W/2,W/2]$ and identical for both partners, for $W=t$ and $2t$ (one realization each). Black lines, walls predicted by equation~(4) of the main text (solid, $M_+=0$; dashed, $M_-=0$). \textbf{d},~Index along the plaquette row $y=0$ compared with equation~(4) (thick grey).}
\label{fig:S3}
\end{figure}

\begin{figure}[H]
\centering
\includegraphics[width=\textwidth]{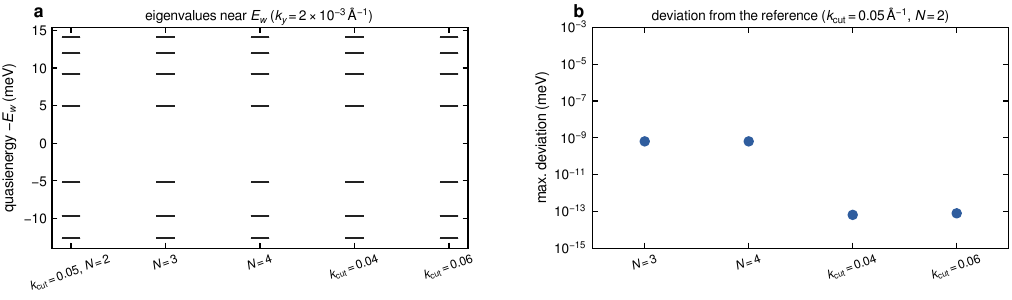}
\caption{\textbf{Convergence of the exact Floquet calculations.} \textbf{a},~Quasienergies near the wall energy $E_w$ at $k_y=2\times10^{-3}\,\text{\AA}^{-1}$ for the $\sigma^+$ line focus of Fig.~5b, for different numbers of harmonics $|n|\le N$ and plane-wave cutoffs $k_{\mathrm{cut}}$ (in \AA$^{-1}$). \textbf{b},~Maximal deviation from the reference calculation ($k_{\mathrm{cut}}=0.05\,\text{\AA}^{-1}$, $N=2$).}
\label{fig:S4}
\end{figure}

Supplementary Fig.~\ref{fig:S1} shows the radial spread of the exact eigenstates near the wall energy. For 4\,QL at 0.80\,eV ($\kappa=0.38$) the chiral branches are confined to r.m.s.\ widths of 39\,nm (inner wall) and 51\,nm (outer wall). For 5\,QL at 1.5\,eV ($\kappa=1.40$) no state near the wall energy is bound to a wall: the would-be ring modes hybridize with a continuum spread over the whole beam. Note that $\kappa>1$ requires $|D|>\Delta_1$. For 5\,QL this holds already without light, so that the $k\cdot p$ model of ref.~\cite{zhang2010} is not gapped at large $k$ ($k\gtrsim0.2\,\text{\AA}^{-1}$). The delocalization in Supplementary Fig.~\ref{fig:S1}c occurs at long wavelengths (spreads of $\sim1\,\upmu$m, where the $k^2$ terms are negligible) and is captured by the linearized wall problem above; it is not caused by the large-$k$ band overlap, whose grid-scale states near the origin we omit. The parameter set is nevertheless best avoided.

\section*{Supplementary Note 8: Substrate inversion asymmetry}
\addcontentsline{toc}{section}{Supplementary Note 8: Substrate inversion asymmetry}
With $\tilde V\tau_z$ added to equation~(1) of the main text, $\Pi$ is no longer conserved. At $\mathbf{k}=0$ the effective Hamiltonian of the film driven by circularly polarized light is $M\tau_x+\tilde V\tau_z+g\sigma_z$ (up to a constant), with $g=\sigma(\vF^2/\hw)I$ and $M=\Delta_0-\Delta_1I$. Its eigenvalues $\pm g\pm(M^2+\tilde V^2)^{1/2}$ close the gap at $|g|=(M^2+\tilde V^2)^{1/2}$. Time reversal still enforces $C(-\sigma)=-C(\sigma)$. Four-band Chern numbers confirm that the QAH onset follows this condition (for 4\,QL with $\tilde V=53$\,meV, $C=0$ at $0.95$ and $C=-1$ at $1.05$ times the predicted onset). For large $\tilde V$ the direct gap of $H^{\mathrm{eff}}$ also closes and reopens on a ring around $\Gamma$ below the onset, without a change of $C$ (for 4\,QL at $\tilde V=53$\,meV, at $I\approx0.6I_{\mathrm{th}}$, on a ring of radius $\approx0.014\,\text{\AA}^{-1}$); the pre-onset window is therefore only weakly gapped. The exact $\Gamma$-point solution in the rotating frame gives the thresholds in parentheses in Supplementary Table~\ref{tab:sia}.

\begin{table}[H]
\centering
\caption{\textbf{Substrate asymmetry.} Threshold intensity of the QSH$\to$QAH transition for circularly polarized light at $\hw=0.80$\,eV relative to its value at $\tilde V=0$, from the $\Gamma$-point condition at leading order (exact rotating-frame solution in parentheses). For 2 and 3\,QL ($\Lambda<1$) the upper end of the QAH window (QAH$\to$NI) is given after the slash. Fitted values of $\tilde V$ from ref.~\cite{zhang2010}.}
\label{tab:sia}
\small\sffamily
\begin{tabular}{lcccc}
\toprule
film & $\tilde V=0$ & 20\,meV & 38\,meV & fitted $\tilde V$\\
\midrule
2\,QL ($\Lambda=0.55$) & 1\,/\,3.45 & 1.04 (1.04)\,/\,3.42 & 1.14 (1.16)\,/\,3.32 & 1\,/\,3.45 ($\tilde V=0$)\\
3\,QL ($\Lambda=0.70$) & 1\,/\,5.62 & 1.10 (1.12)\,/\,5.51 & 1.40 (1.47)\,/\,5.21 & 1.40 (1.47)\,/\,5.21 (38\,meV)\\
4\,QL ($\Lambda=1.09$) & 1 & 1.31 (1.34) & 2.08 (2.21) & 3.03 (3.30) (53\,meV)\\
5\,QL ($\Lambda=2.22$) & 1 & 1.59 (1.64) & 2.70 (2.86) & 4.05 (4.40) (57\,meV)\\
\bottomrule
\end{tabular}
\end{table}

\section*{Supplementary Note 9: Rotation and connectivity of petal patterns}
\addcontentsline{toc}{section}{Supplementary Note 9: Rotation and connectivity of petal patterns}
For $\sigma^+(\mathrm{LG}_\ell+c\,\ee^{\ii\varphi_0}\mathrm{LG}_{-\ell})$ the amplitude is $f(r)(\ee^{\ii\ell\varphi}+c\,\ee^{\ii\varphi_0}\ee^{-\ii\ell\varphi})$ with $f(r)\propto(\sqrt2r/w)^{|\ell|}\ee^{-r^2/w^2}$, so that
\begin{equation}
I(r,\varphi)=f(r)^2\big[1+c^2+2c\cos(2\ell\varphi-\varphi_0)\big],\qquad\sigma=+1.
\end{equation}
The pattern is invariant under $\varphi\to\varphi+\pi/\ell$ and rotates rigidly by $\varphi_0/2\ell$ when $\varphi_0$ is changed. Along the ring of maximal $f$, $I$ varies between $f_{\max}^2(1-c)^2$ and $f_{\max}^2(1+c)^2$; with the peak intensity $u_{\mathrm{pk}}$ (in units of $\Delta_0/\Delta_1$) attained at $f_{\max}^2(1+c)^2$, the written region ($u>u_c=1/(1+\Lambda)$) is a connected annulus if $u_{\mathrm{pk}}(1-c)^2/(1+c)^2>u_c$, that is for $c<c^*$ with
\begin{equation}
\frac{1-c^*}{1+c^*}=\big[(1+\Lambda)u_{\mathrm{pk}}\big]^{-1/2}.
\end{equation}
For $c>c^*$ it splits into $2|\ell|$ islands. Each connected component of the written region contributes one chiral loop per boundary, so the number of loops jumps from 2 to $2|\ell|$ at $c^*$ (Fig.~4e: $c^*=0.245$ for $u_{\mathrm{pk}}=1.3$ and $\Lambda=1.09$).

\section*{Supplementary Note 10: Fields, intensities and fluences}
\addcontentsline{toc}{section}{Supplementary Note 10: Fields, intensities and fluences}
In units $e=\hbar=1$ the vector potential is measured in \AA$^{-1}$ and $\mathbf{E}=-\partial_t\mathbf{A}$. For circular polarization of amplitude $A$, the in-plane field rotates with constant magnitude $E=\omega A$ and $\langle|\mathbf{E}|^2\rangle=\omega^2I$; the vacuum intensity is $c\varepsilon_0\langle|\mathbf{E}|^2\rangle$ (twice the value $\tfrac12c\varepsilon_0E_0^2$ of a linearly polarized wave of amplitude $E_0$). For 4\,QL at $\hw=0.80$\,eV, $I_c=1.68\times10^{-3}\,\text{\AA}^{-2}$, $A_c=0.041\,\text{\AA}^{-1}$, $E_c=3.28\times10^8$\,V\,m$^{-1}$ and $c\varepsilon_0E_c^2=28.5$\,GW\,cm$^{-2}$. The textures of Figs.~2--4 use peak intensities of $2.07I_c$ (full-Poincar\'e beam), $2.56I_c$ ($\sigma^+\mathrm{LG}_1$ at $A=1.6A_c$) and $2.71I_c$ (petals, $u_{\mathrm{pk}}=1.3$), that is 59, 73 and 77\,GW\,cm$^{-2}$ in vacuum, or 5.9--7.7\,mJ\,cm$^{-2}$ for a 100-fs pulse. For a film much thinner than the wavelength on a substrate of refractive index $n_s$, the in-plane field at the film is $2/(1+n_s+Z_0\sigma_s)\approx2/(1+n_s$) times the incident field ($Z_0\sigma_s\approx0.01$; Methods), so the incident intensity must be larger by $(1+n_s)^2/4$ (1.9 for sapphire, $n_s\approx1.75$ at 1550\,nm).

\paragraph{Longitudinal field.} In the paraxial approximation a focused beam also carries a longitudinal field, $E_z=(\ii/k_0)\nabla\cdot\mathbf{E}_\parallel$ in vacuum. At the walls of the beams of Figs.~2 and 4 its amplitude is 0.07--0.5 times that of the in-plane field, the largest values occurring next to the L-line of the full-Poincar\'e beam. In the film, $E_z$ produces an oscillating potential difference between the two surfaces, $\tfrac12U_z\cos(\omega t+\phi)\tau_z$ with $U_z=eE_zd$ ($d\approx3.8$\,nm for 4\,QL). Because $\tau_z$ commutes with the Dirac and particle--hole terms, this term enters the leading-order effective Hamiltonian only through a cross term with $\Delta_1\{\mathbf{k},\bA\}\tau_x$, which vanishes at $\Gamma$; its main effect is to rescale $\Delta_0$ and $\Delta_1$ by $J_0(U_z/\hw)$. Exact four-band Floquet calculations for circularly polarized light confirm this: $U_z=0.15$ and $0.31$\,eV lower the threshold intensity by 0.50\% and 2.0\%, independently of $\phi$ (0.48\% and 1.9\% from the rescaling), and $U_z=0.15$\,eV changes the quasienergies at the channel momenta by less than 0.2\,meV. Inside the film $E_z$ is further reduced by the out-of-plane dielectric function, which for bulk \Bi\ is large near 1550\,nm, below a strong $c$-axis interband resonance at 1.05\,eV\cite{esslinger2014}; for $|\varepsilon_{zz}|\ge10$, $U_z\le90$\,meV and $1-J_0(U_z/\hw)\le3.2\times10^{-3}$ everywhere. Even without any screening ($U_z\le0.9$\,eV), the rescaling displaces the walls of the full-Poincar\'e beam by less than 0.06\,$\upmu$m and leaves its domain pattern unchanged.

\section*{Supplementary Table 3: Parameters of the figures}
\addcontentsline{toc}{section}{Supplementary Table 3: Parameters of the figures}
\begin{table}[H]
\centering
\caption{\textbf{Parameters of the calculations.} Laguerre--Gaussian modes are normalized as $\mathrm{LG}_\ell=(\sqrt2r/w)^{|\ell|}\ee^{-r^2/w^2}\ee^{\ii\ell\varphi}$ and the amplitudes $a_\pm$ are given in units of $(\Delta_0/\Delta_1)^{1/2}$, so that $|a_+|^2+|a_-|^2=u$; $u_{\mathrm{pk}}$ is the peak value of $u$.}
\label{tab:params}
\footnotesize\sffamily
\begin{tabular}{p{0.11\textwidth}p{0.83\textwidth}}
\toprule
Fig. 1 & 4\,QL \Bi\ ($\Delta_0=35$\,meV, $\Delta_1=10$\,eV\,\AA$^2$, $\vF=2.95$\,eV\,\AA), $\hw=0.80$\,eV, $\Lambda=1.088$; full-Poincar\'e beam $a_+=\sqrt{0.6}\,\mathrm{LG}_0$, $a_-=\sqrt2\,\mathrm{LG}_1$, $w=2\,\upmu$m; (e) $D=0$, 21 harmonics\\
Fig. 2 & as Fig. 1, $D=-8$\,eV\,\AA$^2$, $\tilde V=0$ (also Figs. 3--5), $w=2\,\upmu$m, $A=1.6A_c$ ($u_{\mathrm{pk}}=1.226$), $\ell=1,2$; $\Delta r=2.5$\,nm, $r\le7\,\upmu$m, $-160\le m<160$\\
Fig. 3 & lattice $64\times64$, $t=1$, $B=0.6$, $M_0=1.5$ ($\xi=0.67a$), $\Lambda=1.088$; petals $w=14a$, $u_{\mathrm{pk}}=1.3$; full-Poincar\'e beam $a_+=\mathrm{LG}_0$, $a_-=\sqrt2\,\mathrm{LG}_1$, $w=20a$; pinwheel $w=18a$, $u_{\mathrm{pk}}=1.3$; checkerboard of period $22a$ with envelope $\ee^{-(r/26a)^8}$, $u_{\mathrm{pk}}=1.3$; Kitaev disk radius $5a$; LDOS window $|E|<0.2t$\\
Fig. 4 & (a--c) $a_+=\sqrt{0.6p}\,\mathrm{LG}_0$, $a_-=\sqrt{2p}\,\mathrm{LG}_1$, $w=2\,\upmu$m, with $D$; (d,e) $u_{\mathrm{pk}}=1.3$, $w=2\,\upmu$m; (f) as Fig. 3d\\
Fig. 5 & 4\,QL, $\hw=0.80$\,eV, with $D$; (a) uniform $\sigma^+$, $A=1.6A_c$, $N=8$; (b,d) $\sigma^+$ line focus $A(x)=1.6A_c\cos^8(\pi x/L)$, $L=4\,\upmu$m, $k_{\mathrm{cut}}=0.05\,\text{\AA}^{-1}$, $N=2$; (c) $a_+=A\cos\theta$, $a_-=A\sin\theta$, $\theta=\tfrac{\pi}{4}[1+\cos(2\pi x/L)]$, $u=0.85$, $L=8\,\upmu$m, $k_{\mathrm{cut}}=0.04\,\text{\AA}^{-1}$, $N=2$\\
Fig. 6 & (a) exact $\Gamma$-point solution (Supplementary Note~3), thin dashed leading order; Table 1; (b) 4\,QL as Fig. 2; 5\,QL at $\hw=1.5$\,eV, $A=2A_c$, $w=2\,\upmu$m; (c) $\hw=0.80$\,eV\\
\bottomrule
\end{tabular}
\end{table}

\section*{Supplementary Table 4: Quantization of the local Chern index}
\addcontentsline{toc}{section}{Supplementary Table 4: Quantization of the local Chern index}
\begin{table}[H]
\centering
\caption{\textbf{Quantization of Kitaev's local Chern index.} Plaquettes of the lattice textures of Fig.~3 of the main text (and of the full-Poincar\'e texture with disorder, Supplementary Fig.~\ref{fig:S3}) in the region $|x|,|y|<22.5a$, grouped by the phase predicted by equation~(4) of the main text; $d$ is the distance from the nearest site adjacent to a predicted wall. $N$, number of plaquettes with $d\ge4a$, and the maximal deviations of $C$ and of the partner indices $C_\pm$ from their predicted values among them; last column, $C$ at the plaquettes with the largest $d$ (in parentheses). In the narrow $C=+1$ ring of the full-Poincar\'e texture and in the checkerboard squares the largest $d$ is comparable to the radius $5a$ of the disk over which the index is evaluated. The NI strips contain no plaquette with $d\ge4a$ and are not listed.}
\label{tab:quant}
\footnotesize\sffamily
\begin{tabular}{llcccc}
\toprule
texture & domain & $N$ & $\max|C-C_{\mathrm{pred}}|$ & $\max|C_\pm-C_{\pm,\mathrm{pred}}|$ & $C$ at largest $d$\\
\midrule
petal beam & $C=-1$ & 40 & 0.002 & 0.001 & $-0.999$ ($5.1a$)\\
 & QSH & 557 & 0.000 & 0.000 & --\\
\addlinespace
full-Poincar\'e beam & $C=-1$ & 37 & 0.002 & 0.002 & $-1.000$ ($7.1a$)\\
 & $C=+1$ & 0 & -- & -- & $+0.991$ to $+0.993$ ($3.6a$)\\
 & QSH & 144 & 0.000 & 0.000 & --\\
\addlinespace
helicity pinwheel & $C=-1$ & 132 & 0.001 & 0.001 & $-0.999$ ($7.1a$)\\
 & $C=+1$ & 132 & 0.001 & 0.001 & $+0.999$ ($7.1a$)\\
 & QSH & 193 & 0.000 & 0.000 & --\\
\addlinespace
helicity checkerboard & $C=-1$ & 4 & 0.094 & 0.094 & $-0.906$ ($4.0a$)\\
 & $C=+1$ & 5 & 0.122 & 0.122 & $+0.878$ to $+0.989$ ($4.0a$)\\
 & QSH & 72 & 0.000 & 0.000 & --\\
\addlinespace
full-Poincar\'e, $W=t$ & $C=-1$ & 37 & 0.001 & 0.001 & $-1.000$ ($7.1a$)\\
 & $C=+1$ & 0 & -- & -- & $+0.989$ to $+0.992$ ($3.6a$)\\
 & QSH & 144 & 0.000 & 0.001 & --\\
\addlinespace
full-Poincar\'e, $W=2t$ & $C=-1$ & 37 & 0.001 & 0.001 & $-1.000$ ($7.1a$)\\
 & $C=+1$ & 0 & -- & -- & $+0.975$ to $+0.987$ ($3.6a$)\\
 & QSH & 144 & 0.001 & 0.001 & --\\
\bottomrule
\end{tabular}
\end{table}

\section*{Supplementary Table 5: Relation to previous works on Floquet engineering}
\addcontentsline{toc}{section}{Supplementary Table 5: Relation to previous works}
\begin{table}[H]
\centering
\caption{\textbf{Light-induced topology with structured or inhomogeneous drives.} What controls the topology, what property is written, and which boundary/bound states result from it.}
\label{tab:prior}
\footnotesize\sffamily\begin{tabular}{p{0.18\textwidth}p{0.20\textwidth}p{0.23\textwidth}p{0.27\textwidth}}
\toprule
Work & Drive & Optical control of topology & Written structure and boundary states\\
\midrule
Uniform drive of QSH systems\cite{ezawa2013} & uniform, off-resonant & helicity and intensity, globally & phase of the whole sample; sample edges\\
\addlinespace
Floquet vortex states\cite{kim2022,massaro2025,walsh2026} & circularly polarized vortex, resonant & azimuthal phase winds a Rabi coupling & states bound to the vortex core (and sample edges)\\
\addlinespace
Modulated Floquet TIs\cite{katan2013} & resonant drive with spatially varying phase & phase of the drive & phase walls and vortices; same Chern number on both sides of a wall, counter-propagating wall modes, vortex zero modes\\
\addlinespace
Twisted linearly polarized light\cite{bhattacharya2022} & vortex varying on the lattice scale, off-resonant & phase winding (OAM) & Chern insulator; sample edges\\
\addlinespace
Twisted circularly polarized light in graphene\cite{aich2024} & circularly polarized vortex & radial intensity profile at fixed helicity & concentric regions with different Floquet invariants\\
\addlinespace
Counter-rotating beams on a bulk-TI surface\cite{calvo2015} & two half-planes of opposite helicity, resonant & sharp helicity interface on a gapless surface Dirac cone & chiral interface states set by resonant Floquet invariants\\
\addlinespace
Optical-skyrmion beam on TI surface states\cite{mustonen2026} & optical skyrmion & local gap and Dirac velocity & topological and trivial regions; interface geometry set by the OAM\\
\addlinespace
This work & any smoothly structured beam; inversion at $\Gamma$ off-resonant & local intensity $I$ and circular Stokes component $S$ only; phase drops out & $C(\mathbf{r})$ from the universal phase diagram; helicity selects the sign in a time-reversal-symmetric film; adjacent $C=\pm1$ domains; co-propagating channel pairs on L-lines; ponderomotive Klein criterion\\
\bottomrule
\end{tabular}
\end{table}

\section*{Supplementary Note 11: Exact Floquet analysis in the mid-infrared}
\addcontentsline{toc}{section}{Supplementary Note 11: Exact Floquet analysis in the mid-infrared}
{At the photon energies of mid-infrared Floquet experiments\cite{mahmood2016,mciver2020} the threshold field is an order of magnitude lower than at 1550\,nm, but the drive is strong compared with $\hbar\omega$ and the one-photon resonance moves closer to $\Gamma$. We therefore repeated the uniform-drive analysis of Fig.~5a of the main text with exact Floquet calculations ($h_+$, $\sigma^+$ drive, $|n|\le10$, $D$ included) for intensities from the exact $\Gamma$-point threshold $I_{\mathrm{th}}$ to $2.56I_{\mathrm{th}}$ ($A=1.6A_{\mathrm{th}}$, as in Fig.~2). Supplementary Table~\ref{tab:midir} lists the smallest momentum $k_{\mathrm{rep}}$ at which a Floquet state within 2\,meV of the wall energy $E_w=-DI_{\mathrm{th}}$ carries more than 10\% of its weight in the zero-photon sector (the 1\% criterion gives the same values). At 0.16--0.19\,eV, $k_{\mathrm{rep}}\approx0.05\,\text{\AA}^{-1}$, a third of the 1550-nm value. This is still several times the momentum content of the written channels ($\lesssim10^{-2}\,\text{\AA}^{-1}$ at $w=2\,\upmu$m, and less for the wider walls of mid-infrared beams), and the Fourier components of a beam with $w\ge5\,\upmu$m that bridge $\Delta k=0.035\,\text{\AA}^{-1}$ are of order $\exp(-\Delta k^2w^2/4)<\exp(-10^5)$. The channels therefore remain decoupled from the resonant states, as at 1550\,nm, while the Klein ratio drops to $\kappa\approx0.13$.}

\begin{table}[H]
\centering
\caption{\textbf{Exact uniform-drive Floquet analysis versus photon energy} (for 4-QL \Bi). $I_{\mathrm{th}}$, exact $\Gamma$-point threshold, and its ratio to the leading-order value $I_c$; $E_{\mathrm{th}}$ and the vacuum intensity $c\varepsilon_0E_{\mathrm{th}}^2$ for circular polarization; $v_{\mathrm F}A/\hbar\omega$ at $A=1.6A_{\mathrm{th}}$; $k_{\mathrm{rep}}$ as defined in the text; Klein ratio $\kappa$.}
\label{tab:midir}
\small\sffamily\begin{tabular}{cccccccc}
\toprule
$\hbar\omega$ (eV) & $\lambda$ ($\upmu$m) & $I_{\mathrm{th}}/I_c$ & $E_{\mathrm{th}}$ (V\,m$^{-1}$) & $c\varepsilon_0E_{\mathrm{th}}^2$ (GW\,cm$^{-2}$) & $v_{\mathrm F}A/\hbar\omega$ & $k_{\mathrm{rep}}$ (\AA$^{-1}$) & $\kappa$\\
\midrule
0.16 & 7.75 & 0.834 & $3.4\times10^7$ & 0.31 & 0.63 & 0.046 & 0.12\\
0.19 & 6.53 & 0.869 & $4.4\times10^7$ & 0.52 & 0.58 & 0.053 & 0.14\\
0.25 & 4.96 & 0.911 & $6.7\times10^7$ & 1.2 & 0.50 & 0.066 & 0.18\\
0.40 & 3.10 & 0.957 & $1.3\times10^8$ & 4.5 & 0.38 & 0.094 & 0.25\\
0.80 & 1.55 & 0.988 & $3.3\times10^8$ & 28 & 0.24 & 0.158 & 0.38\\
\bottomrule
\end{tabular}
\end{table}

\clearpage
\section*{Supplementary Figures}
\addcontentsline{toc}{section}{Supplementary Figures}

\vspace{6pt}
\section*{Supplementary References}